\documentclass[aps,prd,reprint,superscriptaddress,nofootinbib]{revtex4-1}

\usepackage{amsmath}
\usepackage[dvipsnames]{xcolor}
\usepackage{graphicx}
\usepackage{hyperref}
\usepackage{mathtools}
\usepackage{comment}
\usepackage{cancel}
\usepackage{physics}
\usepackage{mathtools}
\usepackage{adjustbox}
\usepackage{multirow, array, booktabs}
\usepackage[shortlabels]{enumitem}
\usepackage{enumitem} 
\usepackage[caption=false]{subfig}

\hypersetup{
 bookmarksnumbered=true,
 colorlinks=true,
 linkcolor=[rgb]{0.098,0.098,0.439},
 citecolor=[rgb]{0.098,0.098,0.439},
 urlcolor=[rgb]{0.098,0.098,0.439}
  }

\begin{document}

\title{Slow modulation of pulsar timing signals from interacting ultralight dark matter fields}
\author{Doyoung Kim}
\email{ehdud923@kaist.ac.kr}
\author{Yechan Kim}
\email{cj7801@kaist.ac.kr}
\author{Hye-Sung Lee}
\email{hyesung.lee@kaist.ac.kr}
\affiliation{Department of Physics, Korea Advanced Institute of Science and Technology, Daejeon 34141, Korea}
\date{December 2026}

\begin{abstract}
Interactions among multiple ultralight wave dark matter fields can leave distinctive imprints on their gravitational signals.
We investigate a system of two ultralight scalar fields coupled through a quartic mixing interaction and its implications for pulsar timing signals, based on their local dynamics at the present epoch.
The mixing induces a slow exchange of amplitudes between the fields, generating a wave envelope with a slow timescale well separated from the field oscillation period. 
Unlike beating between independent oscillations, this envelope arises from the interaction itself and persists even for degenerate masses when the initial amplitudes differ, with a period set by the mixing strength.
The resulting oscillating gravitational potential imprints the envelope on pulsar timing residuals, together with a slowly varying center of the oscillations that is enhanced as the timing residual accumulates the frequency shift.
This slow modulation can lie on year-to-decade timescales comparable to pulsar timing observation spans.
\end{abstract}

\maketitle

\section{Introduction}

Dark matter (DM) composed of ultralight bosons with masses from $10^{-22}\,{\rm eV}$ to the sub-eV range can exhibit wave-like behavior, often called wave DM~\cite{Baldeschi:1983mq, Turner:1983he, Sin:1992bg, Hu:2000ke, Schive:2014dra, Hui:2016ltb, Ferreira:2020fam, Hui:2021tkt}.
Its large occupation number and long de Broglie wavelength permit a classical wave description.
Such an ultralight mass scale of DM, especially a mass of order $10^{-22}\,{\rm eV}$, has been motivated as a possible explanation for the observed density profile of the dwarf galaxies~\cite{Hu:2000ke, Oh:2010ea, Schive:2014dra, Hui:2016ltb, Ferreira:2020fam, Hui:2021tkt}.
In addition, axion and axion-like particles provide complementary theoretical motivation for ultralight bosonic DM~\cite{Peccei:1977hh, Weinberg:1977ma, Wilczek:1977pj, Arias:2012az}.

Wave DM can be probed by a wide range of methods, from cosmological measurements and astrophysical observations to laboratory experiments. 
The spatial structure of ultralight wave DM is governed by the Schrödinger-Poisson equations, which yield a solitonic core density profile for the galactic halo~\cite{Hu:2000ke, Schive:2014dra, Hui:2016ltb, Ferreira:2020fam, Hui:2021tkt}.
On cosmological scales, the effective pressure of the ultralight wave DM inhibits the growth of density perturbations below a characteristic Jeans scale, suppressing the small-scale matter power spectrum compared to conventional cold DM.
Since a smaller wave DM mass extends this suppression to larger scales, observations of the Lyman-$\alpha$ forest place lower bounds on the mass, with the precise limits depending on the fraction of the ultralight component~\cite{Irsic:2017yje, Kobayashi:2017jcf, Rogers:2020ltq}. 
The sizes and kinematics of stellar systems in ultrafaint dwarf galaxies provide additional constraints on the wave DM mass~\cite{Marsh:2018zyw, Dalal:2022rmp}.

Beyond its spatial structure, wave DM can also be probed through its coherent temporal oscillations.
Wave DM behaves as a classical field that oscillates coherently over characteristic spatial and temporal scales.
Through couplings to Standard Model particles, these oscillations can induce periodic variations in effective couplings and particle masses.
Such variations can produce modulation in atomic clocks~\cite{VanTilburg:2015oza, Arvanitaki:2016fyj, Kennedy:2020bac, Kobayashi:2022vsf, Filzinger:2023qqh}, neutrino-related processes~\cite{Berlin:2016woy, Krnjaic:2017zlz, Huang:2021kam, Dev:2022bae, Losada:2022uvr, ChoeJo:2023ffp, Martinez-Mirave:2024dmw, Kim:2025xum, Cheek:2025kks, FTAiroldi:2026hmu, Chathirathas:2026bgu}, and further observables~\cite{Hees:2018fpg, Guo:2022vxr, ChoeJo:2025hoc}.
These interactions might also connect the evolution of wave DM to the thermal history of the Universe, influencing particle production or generation of the matter-antimatter asymmetry~\cite{ChoeJo:2023cnx, ChoeJo:2024wqr, Plestid:2024kyy, Bertolez-Martinez:2025pgm}.

The coherent oscillations of wave DM also generate time-dependent perturbations of the spacetime metric, providing a direct gravitational probe of its field dynamics.
These metric perturbations induce variations in the observed frequency of pulsar signals, which accumulate into timing residuals accessible to pulsar timing arrays (PTA)~\cite{Khmelnitsky:2013lxt, Porayko:2014rfa, Porayko:2018sfa, EuropeanPulsarTimingArray:2023egv, Hu:2026yop}. 
PTAs monitor the arrival times of pulses from pulsars over many years, providing sensitivity to spacetime perturbations.
Recent observations have revealed evidence for a stochastic gravitational-wave background through inter-pulsar correlations~\cite{NANOGrav:2023gor, EPTA:2023fyk, Reardon:2023gzh, Xu:2023wog}. 
The time-dependent metric can also induce apparent angular displacements of distant sources, offering a complementary detection channel through precision astrometry~\cite{Dror:2024con, Kim:2024xcr}.

Interactions of wave DM can also be probed through PTA observations or astrometric detections, including its couplings to Standard Model particles~\cite{Kaplan:2022lmz, Wu:2024sgk}, self-interactions~\cite{Sarkar:2025tiy}, conformal couplings to gravity~\cite{Smarra:2024kvv}, and the vector- and tensor-field cases~\cite{Guo:2019qgs, PPTA:2021uzb, An:2024axz, Nomura:2025jur}.
In many of these studies, the coherent signal oscillates at a frequency set by the field mass, while interactions can modify its amplitude or introduce additional harmonics, without a timescale parametrically separated from the oscillation period.

Like the visible sector, the dark sector may contain multiple fields that interact with each other, potentially including several ultralight species.
The multiple ultralight fields and their interactions can be motivated by multi-axion models~\cite{Kim:2004rp, Dimopoulos:2005ac, Svrcek:2006yi, Arvanitaki:2009fg}, which provide a framework for exploring wave DM with several coupled components.
Their interactions can lead to rich phenomenology, with effects studied in galactic halos~\cite{Guo:2020tla, Huang:2022ffc, Glennon:2023jsp, Mirasola:2024pmw}, cosmological evolution~\cite{Cyncynates:2021xzw, Cyncynates:2022wlq, Murai:2024nsp}, and black hole superradiance~\cite{Fukuda:2019ewf, Lyu:2025lue, Zhu:2025enp}.
Interaction of ultralight fields can also drive parametric resonance explored in axion models~\cite{Greene:1998pb, Soda:2017dsu, Fukunaga:2019unq, Arvanitaki:2019rax, Co:2020dya, Nakayama:2021avl}, vector fields~\cite{Dror:2018pdh, Masaki:2019ggg, Carenza:2019vzg, Arza:2020eik, Jaeckel:2021xyo}, and gravitational waves~\cite{Kitajima:2018zco, Delgado:2023psl}.
Mixing between ultralight scalar fields can also generate a slowly varying envelope over their rapid oscillations, giving rise to wave-envelope dark matter~\cite{Kim:2026dgd}.

In PTA observations, multiple ultralight fields have been considered without interactions among them, for example, with a continuous mass distribution as a source of a broad frequency spectrum~\cite{Sun:2021yra}.
Even for a single field, interference among wave DM modes with finite velocity dispersion generates a stochastic slow mode, extending PTA sensitivity to higher masses~\cite{Kim:2023kyy, Eberhardt:2024ocm, Dror:2025nvg, Gan:2025icr, Foster:2026mvs}.
Beating signatures in PTA observations can also arise from the frequency difference of the scalar field between the locations of two pulsars~\cite{Brax:2025jzu}, or from two supermassive black hole binaries with nearby frequencies~\cite{Yamamoto:2025pkk}.
In these cases, the slow modulation arises from the velocity dispersion or from a frequency difference, rather than from an interaction among the fields.

The wave envelope in Ref.~\cite{Kim:2026dgd} was studied with one field acting approximately as an oscillating background with a nearly constant envelope, while only the other field couples to another sector.
The other field then follows a Mathieu equation, as in parametric resonance during preheating~\cite{Kofman:1994rk, Kofman:1997yn, Greene:1997fu}, which determines the slow timescale of the envelope, with the backreaction examined numerically.
However, gravitational signals are sourced by both fields.
We therefore consider two fields with comparable amplitudes, whose envelopes evolve together.
Since neither field then acts as a background, the Mathieu description no longer applies even approximately.

In this work, we investigate the pulsar timing signals of two ultralight wave DM fields coupled through a quartic mixing interaction.
We derive slow-envelope equations in the weak-mixing and small-mass-splitting regime.
The interaction induces a slow exchange of amplitudes between the two fields, which modulates the field amplitude.
Unlike beating among independent sources, which requires a frequency difference, this amplitude exchange is driven by the interaction and occurs even for degenerate masses, provided that the initial amplitudes differ.
Through the oscillating pressure, the modulation appears in the pulsar timing residuals as a slowly varying envelope and center of the fast oscillations, with the center enhanced by the time integration.
We restrict the analysis to the local field dynamics at the present epoch.

\section{Envelope dynamics of interacting wave dark matter fields}
 
\begin{figure*}[tb]
    \centering 
    \subfloat[\label{subfig:za_contour}]{%
        \includegraphics[width=0.48\textwidth]{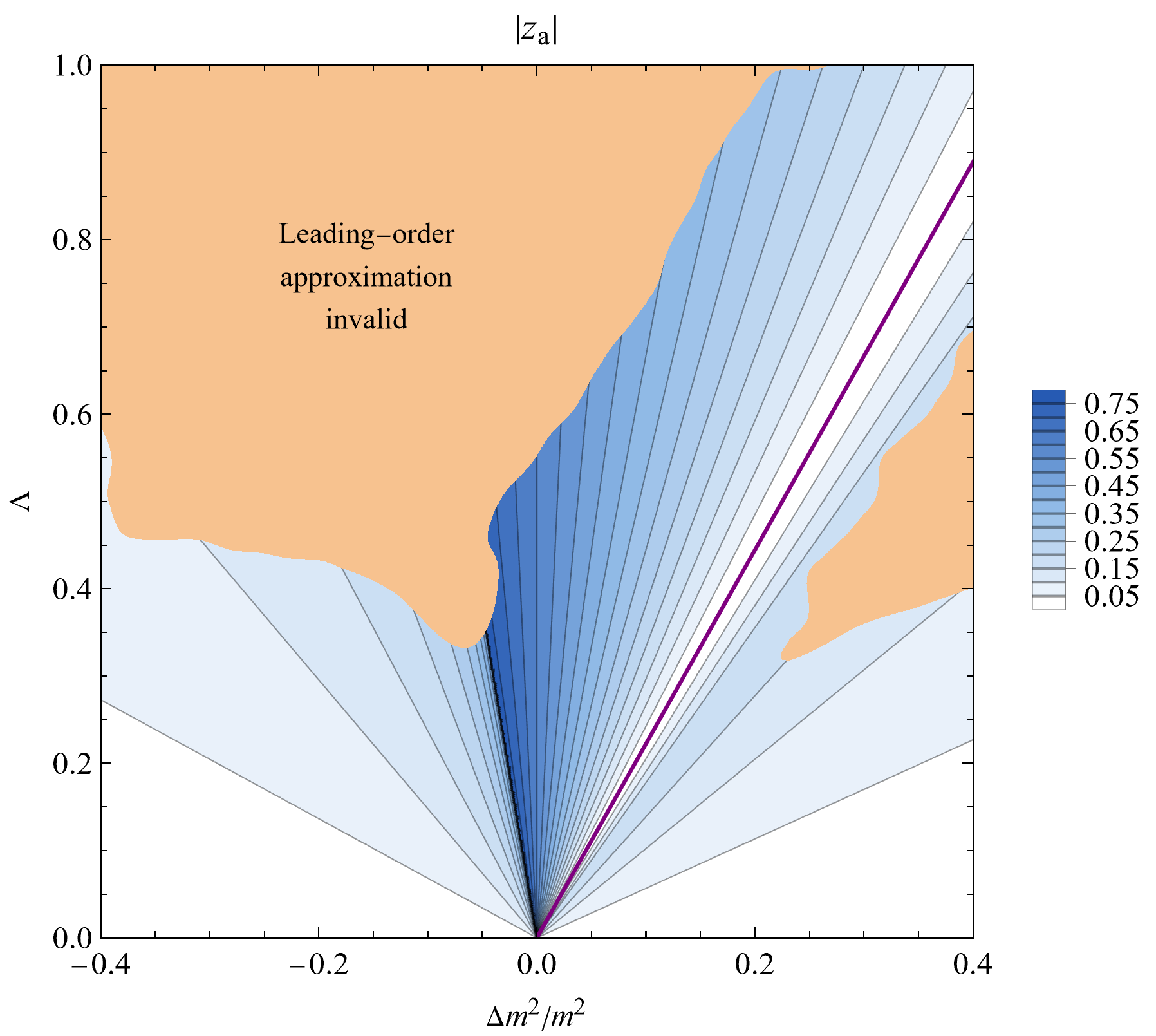}}
    \hfill
    \subfloat[\label{subfig:ws_contour}]{%
        \includegraphics[width=0.48\textwidth]{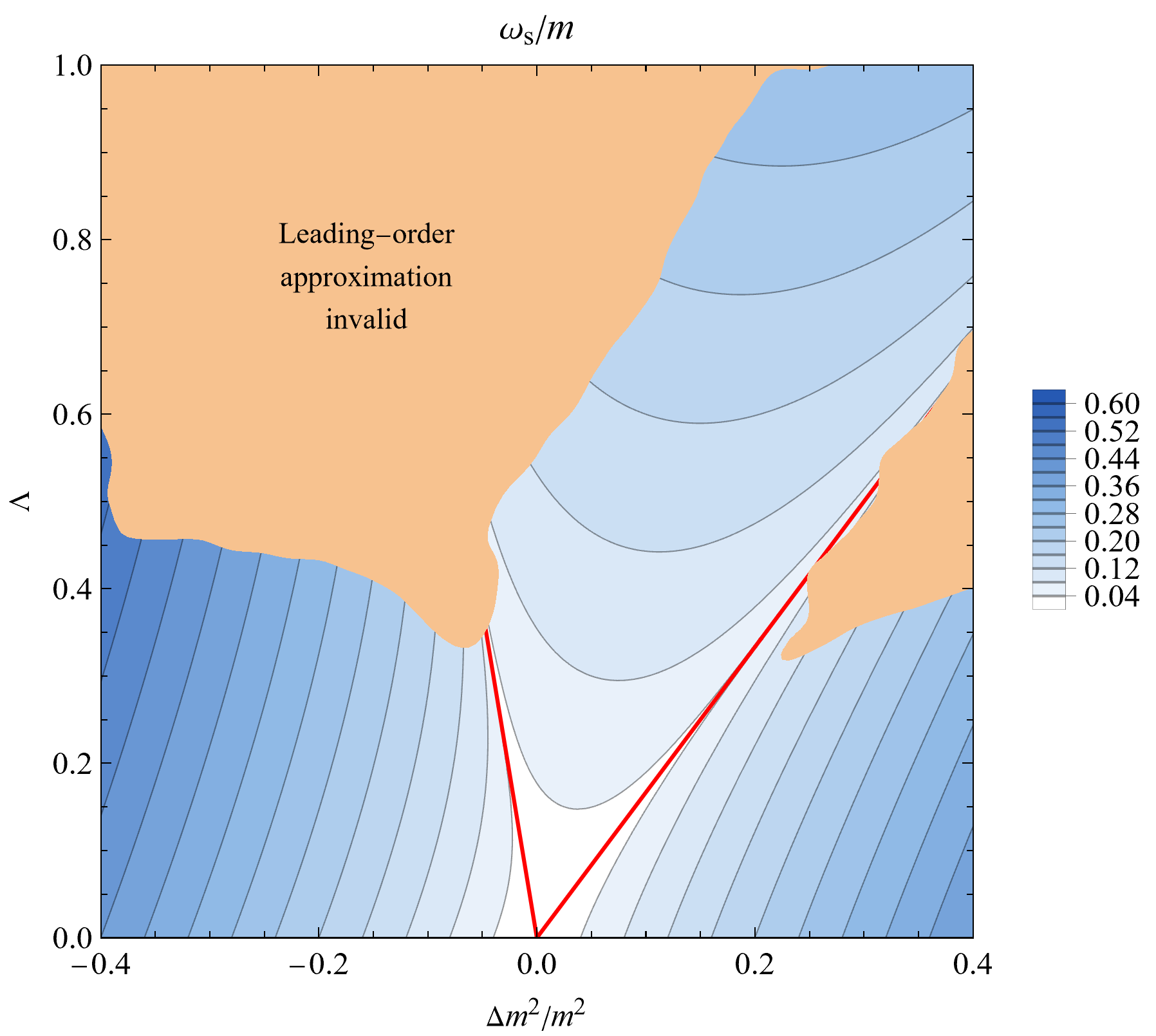}}
    \caption{
    (a) The modulation amplitude $|z_a|$ and (b) the slow frequency $\omega_s = 2\pi / T_s$ normalized by $m$ over the parameter space $(\Delta m^2/m^2,\Lambda)$, for the initial conditions $z(0)=0.6$ and $\psi(0)=0$.
    The purple line indicates where the amplitude modulation vanishes ($|z_a|=0$), while the red lines mark the critical boundaries where the slow oscillation period diverges ($\omega_s\to 0$).
    The orange regions indicate where the leading-order envelope approximation deviates from the full numerical solution by more than 5\% in $|z_a|$ relative to $z(0)$ or in $T_s$, except in narrow bands near the red lines.
    }
    \label{fig:za_ws_contour}
\end{figure*}

Consider two interacting ultralight wave DM scalar fields, $\phi$ and \(\chi\), with masses \(m_\phi\) and \(m_\chi\), respectively, and a positive mixing coupling \(\lambda\), with the potential  
\begin{align} 
V(\phi, \chi) & = \frac12 m_\phi^2 \phi^2
+ \frac12 m_\chi^2 \chi^2
+ \frac12 \lambda \phi^2 \chi^2 .
\label{eq:PotentialV}
\end{align} 
We denote the final interaction term as $V_{\rm int}$. 
The self-interaction terms are not included here to isolate the effect of the mixing.
In the expanding Universe and assuming spatial homogeneity in the scalar fields, the coupled equations of motion are
\begin{equation} 
\begin{split}
\ddot \phi + 3 H \dot \phi  + (m_\phi^2 + \lambda \chi^2) \phi & = 0 , 
\\
\ddot \chi + 3 H \dot \chi  + (m_\chi^2 + \lambda \phi^2) \chi & = 0 ,
\end{split}
\label{eq:coupled_EoM}
\end{equation} 
where $H$ is the Hubble parameter, which can be ignored in the present epoch.
In the limit of vanishing mixing coupling, the equations of motion reduce to those of two independent wave DM fields.  
Since the two fields have comparable amplitudes, we follow the coupled evolution of both fields.

To separate the slow modulation from the fast oscillations, we express the fields in terms of slowly varying amplitudes and phases with a reference carrier frequency \( m\equiv\sqrt{(m_\phi^2+m_\chi^2)/2} \),
\begin{equation}
\begin{split}
    \phi(t) =  \frac12 \left( E_\phi(t) \, e^{i\Theta_\phi(t)} \,e^{-imt}+{\rm c.c.} \right),
    \\
    \chi(t) = \frac12 \left( E_\chi(t) \, e^{i\Theta_\chi(t)} \,e^{-imt}+{\rm c.c.} \right) ,
\end{split}
\label{eq:phi_chi_envelope}
\end{equation}  
where the real quantities $E_{\phi, \chi}$ and $\Theta_{\phi, \chi}$ represent the slowly varying envelopes and phases, respectively. 
The slowly varying phases $\Theta_{\phi,\chi}(t)$ account for the deviations of the instantaneous oscillation frequencies $m-\dot\Theta_{\phi,\chi}(t)$ from the carrier frequency $m$.

The analysis is restricted to the weak-mixing and small-mass-splitting regime,
\begin{equation}
    \Lambda \equiv \frac{\lambda N}{m^2}\ll 1,
    \quad
    \frac{|\Delta m^2|}{m^2}\ll 1,
\end{equation}
where $\Delta m^2=m_\phi^2-m_\chi^2$.
Here, $N \equiv E_\phi^2+E_\chi^2$ denotes the total squared envelope amplitude at the present time. 
We use the slowly varying envelope approximation, averaging over the fast oscillations while retaining the slow evolution of the amplitudes and phases. 
The changes in $E_\phi^2$ and $E_\chi^2$ then cancel at leading order in $\Lambda$ and $|\Delta m^2|/m^2$, so $N$ remains constant at this order.
The conservation of $N$ reflects the invariance of the averaged dynamics under a common phase shift of the two fields.
In this regime, the oscillation frequencies remain close to the carrier frequency $m$, while the amplitudes
$E_{\phi,\chi}$ and phases $\Theta_{\phi,\chi}$ evolve slowly compared with the carrier period.

The strength of the mixing is characterized by $\Lambda$, which compares the mixing-induced contribution to the mass squared with the bare mass term.
Since $N \sim 2\rho/m^2$ is large for ultralight fields, with $\rho$ the total energy density of the two fields, $\Lambda$ of order $0.1$ corresponds to an extremely small quartic coupling.
This feature is shared by quartic self-interactions of ultralight wave DM, where the large field amplitude can make the self-interaction term appreciable relative to the mass term, and thus relevant to the dynamics, even for a tiny coupling~\cite{Cembranos:2018ulm, Garcia:2023abs, Koo:2025jkx}.

To characterize the amplitude exchange between the two fields, we introduce the normalized amplitude imbalance
\begin{equation}
    z\equiv\frac{E_\phi^2-E_\chi^2}{E_\phi^2+E_\chi^2}\in[-1,1], 
\end{equation}
where $z=+1$ corresponds to all the amplitude in $\phi$, while $z=-1$ to that in $\chi$. 
To describe the coupled evolution of the amplitude imbalance and the relative phase $\psi \equiv 2(\Theta_\chi-\Theta_\phi)$, we obtain the leading-order slow-envelope equations
by averaging over the fast oscillations,
\begin{equation}
\begin{split}
    \dot z & = \;  \frac{m \Lambda}{8} (1-z^2)\sin\psi, \\
    \dot\psi & = \;  \frac{\Delta m^2}{m}
    - \frac{m \Lambda}{4} z(2+\cos\psi) .
\end{split}
\label{eq:EoMapproxi}
\end{equation}
The mixing interaction allows a slow exchange of oscillation amplitude between the two fields.
Equation~\eqref{eq:EoMapproxi} takes the form of Hamilton's equations for the canonical pair $(\psi, z)$, whose Hamiltonian is conserved,
\begin{align}
\frac{m\Lambda}{8}\,(1-z^2)(2+\cos\psi) + \frac{\Delta m^2}{m}\, z = \text{constant}.
\label{eq:const}
\end{align}
With $N$ fixed, this equation is equivalent to the conservation of the total energy density.
The trajectories in the $(\psi, z)$ plane thus follow the contours of this conserved quantity, so that $z(t)$ oscillates and the amplitude exchange repeats periodically.
As a result, the individual field amplitudes are slowly modulated, producing a wave-envelope structure.

The oscillation of $z(t)$ is described by its center $z_c=(z_{\max}+z_{\min})/2$, amplitude $|z_a|=(z_{\max}-z_{\min})/2$, and slow frequency $\omega_s=2\pi/T_s$, where $T_s$ is the oscillation period.
When the slow oscillation is approximately harmonic, it can be expressed as
$z(t) \simeq z_c + z_a \cos(\omega_s t)$, and the envelope amplitudes follow
\begin{equation}
\begin{split}
E_\phi^2 & \simeq \; \frac N2 \left[1+z_c+ z_a \cos (\omega_s t)\right],
\\
E_\chi^2 & \simeq \; \frac N2\left[1-z_c- z_a  \cos (\omega_s t)\right] .
\end{split}
\label{eq:E2}
\end{equation}
Since $N$ is conserved, the squared amplitudes of the two fields are modulated in opposite phase.

Figure~\ref{fig:za_ws_contour} shows the envelope modulation amplitude $|z_a|$ and the normalized slow frequency $\omega_s/m$ as functions of the mass splitting $\Delta m^2/m^2$ and the dimensionless mixing strength $\Lambda$, for fixed initial conditions $z(0)=0.6$ and $\psi(0)=0$.
Other initial conditions within the same regime of the slow dynamics lead to qualitatively similar behavior.
We obtain these quantities from the nonlinear slow-envelope equations, without imposing the single-harmonic approximation for $z(t)$. 
We determine $|z_a|$ from the turning points of $z(t)$ and compute $T_s$ as twice the time between successive turning points.

For degenerate masses, the oscillation is centered at $z_c=0$, and the modulation amplitude reaches $|z_a|=z(0)$.
With increasing positive mass splitting, the amplitude initially decreases and vanishes at the purple line ($|z_a| \to 0$), where the initial condition corresponds to a fixed point of Eq.~\eqref{eq:EoMapproxi}. 
Beyond this line, the amplitude increases again.
For negative mass splitting, the amplitude instead increases with increasing $|\Delta m^2|$ up to the critical boundary (red line), and does not vanish at a finite mass splitting.
The asymmetry under sign reversal of $\Delta m^2$ arises from the fixed initial imbalance.
In both regions, the slow frequency approaches zero ($\omega_s\to 0$) at the critical boundaries.
Near these boundaries, the oscillation becomes strongly anharmonic.
When the mass splitting dominates over the mixing, the amplitude exchange is suppressed, and the slow frequency is predominantly determined by the mass splitting.
Since Eq.~\eqref{eq:const} depends on $\Delta m^2$ and $\Lambda$ only through their ratio at fixed initial conditions, the contours of $|z_a|$ are straight rays from the origin.

To assess the validity of the leading-order envelope equation in Eq.~\eqref{eq:EoMapproxi}, we compare it with numerical solutions of the full equations of motion in Eq.~\eqref{eq:coupled_EoM}, neglecting the Hubble friction.
We regard the approximation as valid when the deviation in $|z_a|$ is below 5\% of $z(0)$ and the relative deviation in $T_s$ is below 5\%.
The orange regions in Fig.~\ref{fig:za_ws_contour} indicate where this criterion is violated, with their boundaries smoothed for display.
Outside the valid region, the envelope modulation may persist in the full solution, although its amplitude and period are no longer accurately described by the envelope equations.
For much larger $\Lambda$, well beyond this range, the full solution becomes increasingly irregular, and the amplitude exchange no longer follows a periodic pattern.
For degenerate masses, the approximation remains valid up to $\Lambda \simeq 0.55$.
For negative mass splitting, it breaks down over a broad region with $\Lambda \gtrsim 0.4$.
Around the purple line, the approximation remains valid up to $\Lambda = 1$, since the initial condition lies close to the fixed point and $z$ undergoes only a small oscillation around it.
The relative deviation in $T_s$ increases in narrow bands near the red lines, where $T_s$ diverges. 
These bands also violate the criterion but are not shown as orange regions in the figure.
Small irregularities in the boundaries of the invalid region arise from numerical artifacts.

Since Fig.~\ref{fig:za_ws_contour} depends only on dimensionless parameters, it applies to any mass scale and does not include constraints that require fixing $m$.
Such constraints arise because the mixing interaction may induce radiative corrections to the scalar potential and affect the cosmological evolution of the fields~\cite{Cyncynates:2021xzw, Cyncynates:2022wlq, Murai:2024nsp}, whose higher energy density at earlier times makes the mixing more significant.
The present analysis considers the late-time field dynamics only, assuming sufficiently small radiative corrections and a cosmological history compatible with the present-day configurations.
Since the coupling required for $\Lambda$ of order 0.1 is extremely small, its loop corrections to the masses and to the coupling itself are highly suppressed.
To avoid an early epoch dominated by the quartic term, one can consider a late activation of the coupling~\cite{Knapp-Perez:2025tns}.
For example, the operator $S^2 \phi^2\chi^2/(2M_* ^2)$, where $M_\ast$ is the cutoff scale, generates $\lambda= v_S^2 /M_* ^2$ when an additional scalar $S$ acquires a vacuum expectation value $v_S$ at late times.   
Such an activation through symmetry breaking is analogous to symmetron-like models~\cite{Hinterbichler:2010es, Hinterbichler:2011ca}.
Alternatively, an interaction that saturates at large field amplitudes, such as $\tfrac12 c M^2\, \phi^2\chi^2/[(M^2+\phi^2)(M^2+\chi^2)]$, with a mass scale $M$, remains nearly constant when averaged over the fast oscillations while the field amplitudes exceed $M$, and reduces to the mixing with $\lambda = c/M^2$ once they fall below it.
A detailed analysis of the activation mechanism, cosmological history, and radiative stability is beyond the scope of this work.

\section{Slow modulation in pulsar timing signals}

The coupled dynamics of interacting wave DM modifies the oscillating pressure and the resulting gravitational potentials, producing pulsar timing signals that evolve on two well-separated timescales rather than as a single-harmonic oscillation.
The energy-momentum tensor of the scalar fields is
\begin{align}
T_{\mu\nu} = & \; 
\partial_\mu \phi \partial_\nu \phi 
+ \partial_\mu \chi \partial_\nu \chi \nonumber \\
& \; + g_{\mu\nu} \left( - \frac 12 (\partial \phi)^2 - \frac 12 (\partial \chi)^2 - V(\phi, \chi) \right) .
\end{align} 
The metric signature is $(-,+,+,+)$ and spatial variations of the fields are neglected here.
The energy density $\rho$ and the pressure $P$ are
\begin{equation} 
\begin{split}
T_{00} & = \rho = \frac 12 ( \dot \phi^2 + \dot \chi^2 ) + V(\phi, \chi) , \\
T_{ij} & = P \delta_{ij} = \left[ \frac 12 ( \dot \phi^2 + \dot \chi^2 )- V(\phi, \chi) \right] \delta_{ij}.
\end{split}
\end{equation} 
Although the total energy density is conserved in the absence of cosmic expansion, the pressure oscillates as the fields evolve.

In the Newtonian gauge, the perturbed metric is
\begin{align}
ds^2 =  - \big( 1 + 2\Psi({\bf x}, t) \big) dt^2 + \big( 1 - 2 \Phi({\bf x}, t) \big) \delta_{ij} dx^i dx^j .
\end{align} 
The relevant part is the time-dependent gravitational potential $\Phi_a = \Phi - \langle \Phi \rangle$, sourced by the oscillating pressure $P_a=P-\langle P\rangle$, where $\langle \cdots \rangle$ denotes the long-time average.
The static potentials produce only constant frequency shifts and propagation delays, which do not contribute to the oscillating timing residuals considered here.
From the equations of motion, one can find
\begin{equation}
    \frac{1}{4}\frac{d^2}{dt^2}(\phi^2+\chi^2)=P-V_{\text{int}} .
\label{eq:PVint_Relation}
\end{equation}
When this equation is averaged over sufficiently long times, the total derivative vanishes, yielding
$\langle P\rangle=\langle V_{\rm int}\rangle$.
This induced mean pressure is discussed later in this section.

Subtracting the time-averaged pressure from the spatial trace of the Einstein equations, and neglecting the spatial-gradient contribution, we obtain
\begin{align}
    \ddot{\Phi}_a \simeq 4\pi G P_a .
    \label{eq:EFEtrace}
\end{align}
The potential $\Phi_a$ therefore inherits the nonharmonic time dependence of the coupled fields. 
Neglecting the spatial gradients requires the oscillation frequency to exceed the typical wavenumber $k \sim m v_{\rm DM}$, which also holds for the slowly varying component, except where $\omega_s \lesssim m v_{\rm DM}$.
Integrating Eq.~\eqref{eq:EFEtrace} twice with respect to time, we obtain
\begin{align}
\label{eq: grav potential}
    \frac{\Phi_a}{4\pi G} \simeq
    &  \; \frac{1}{4} \big( \phi^2+\chi^2 - \langle \phi^2+\chi^2 \rangle \big) 
     \nonumber \\
     & + \int_{t_i}^t dt' \int_{t_i}^{t'} dt'' \, \big( V_{\rm int} - \langle V_{\rm int} \rangle \big).
\end{align}
The integration constants, which depend on $t_i$, are fixed by requiring a bounded oscillating potential and absorbing constant contributions into the static part.
The first term contains the oscillations of the two scalar fields, including their interference due to the phase difference, while the second term accounts for the contribution of the mixing potential.

At leading order, the relative change of the frequency $\Omega$ is
\begin{align}
\frac{\Omega(t') - \Omega_0}{\Omega_0}
\simeq 
& \; \big( \Phi({\bf x'}, t') - \Phi({\bf x}_0, t_0) \big) 
\\
& - \int_{t_0}^{t'} n_i \partial_i \big( \Phi({\bf x}'', t'') + \Psi({\bf x}'', t'') \big) dt'' , 
\nonumber
\end{align}
where $n_i$ is the unit vector along the propagation direction.
The second term involves the spatial gradient of the potentials and is suppressed by $k/\omega$, so we neglect it at leading order.
The delay $\Delta \tau$ of the arrival time at $t$ is given by the integral of the relative change in the frequency 
\begin{align}
\Delta \tau(t) = - \int_{0}^t \frac{\Omega(t') - \Omega_0}{\Omega_0} dt',
\end{align}
where $\Omega_0$ is the frequency at the pulsar emission at $t_0$, and $\Omega(t')$ is the arrival frequency at the detector at $t'$.
Here, the emission point $\mathbf{x}_0$ and time $t_0 = t' - L$ are not fixed but vary with the arrival time, where $L$ is the distance to the pulsar, so that $\Phi(\mathbf{x}_0, t_0)$ also oscillates and gives the pulsar term. 
Since $L \sim {\rm kpc}$ exceeds the coherence length of the field for the benchmark mass, the field configuration at the pulsar is effectively independent of that at the Earth, so the pulsar term differs among pulsars.
We therefore show the Earth term $\Delta\tau_E$, which is common to all pulsars.

\begin{figure}[tb]
    \centering
    \includegraphics[width=0.5\textwidth]{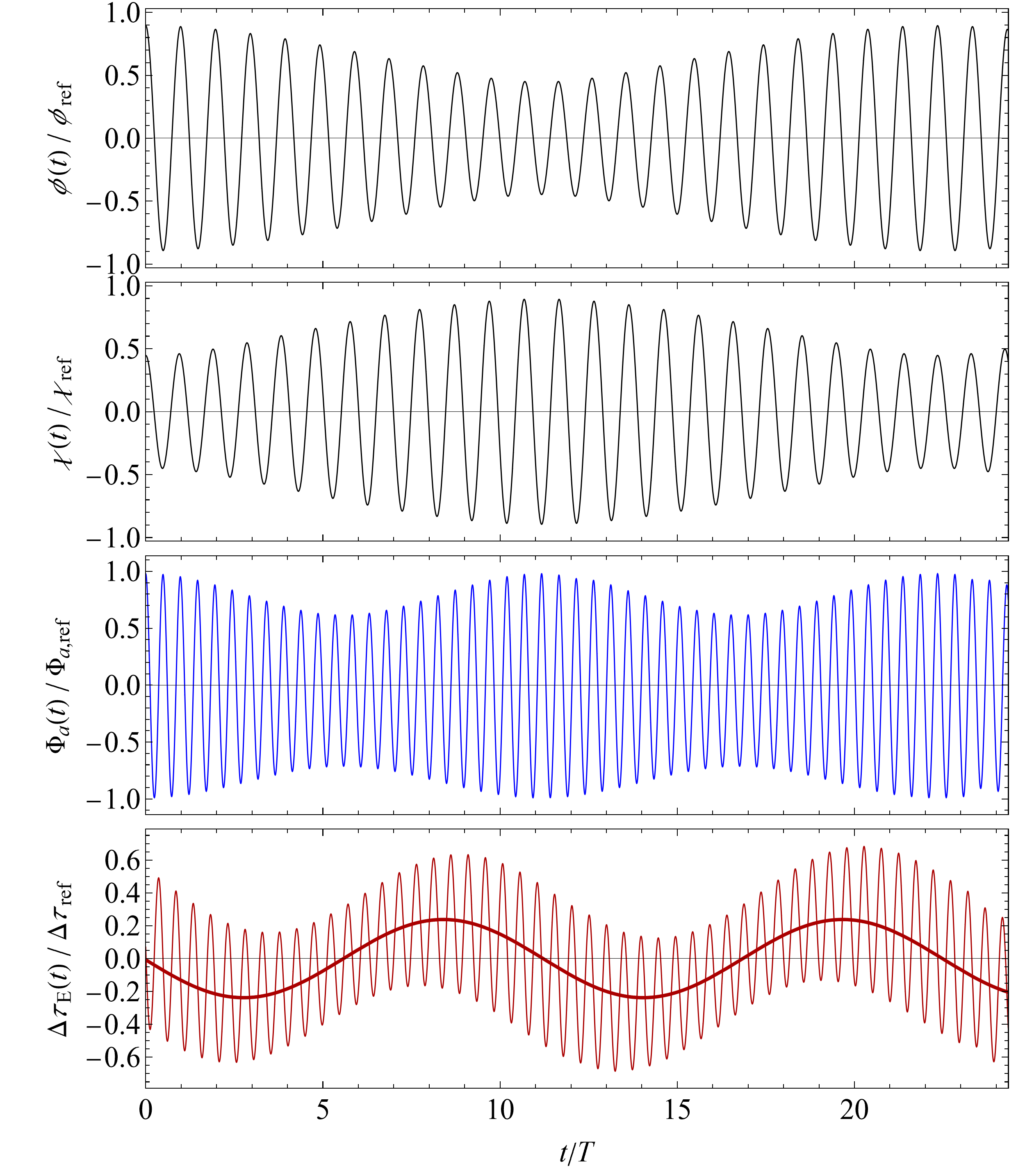}
    \caption{
    Time evolution of the two scalar fields $\phi(t)$ and $\chi(t)$, the oscillating gravitational potential $\Phi_a(t)$, and the Earth term of the pulsar timing residual $\Delta\tau_E(t)$.
    The vertical axes are normalized by the reference values, and $T = 2\pi/m$ is the reference carrier period.
    In the final panel, the center of oscillations in $\Delta\tau_E$ varies over time, as indicated by the thick line.
    }
    \label{fig:PTAsignal}
\end{figure}

Figure~\ref{fig:PTAsignal} illustrates the resulting dynamics of fields $\phi$ and $\chi$, the gravitational potential $\Phi_a$, and the Earth term $\Delta\tau_E$ of the pulsar timing residual at the present epoch, obtained from the numerical solution of the full coupled equations of motion. 
We use $m = 10^{-22}$~eV, $\Delta m^2 = 0$, $\Lambda = 0.2$, and $z(0) = 0.6$, with the local DM density $\rho_{\rm DM} = 0.3\,{\rm GeV/cm^3}$~\cite{Hui:2021tkt}.
The fields are initially released from rest.
The resulting quantities are normalized by the reference values defined as $\phi_{\rm ref} = \chi_{\rm ref} \equiv \sqrt{N}$, $\Phi_{a,{\rm ref}} \equiv \pi G N/2$, and 
\begin{equation}
\begin{split}
\Delta\tau_{\rm ref} & \equiv \frac{\pi G N}{2m} 
\simeq 0.03\ {\rm ns}\left(\frac{\rho}{0.3\ {\rm GeV/cm^3}}\right)\left(\frac{10^{-22}\ {\rm eV}}{m}\right)^3 ,
\end{split}
\label{eq:tau_ref}
\end{equation}
where we use $N \simeq 2\rho/m^2$.
Around this mass, Lyman-$\alpha$ forest observations and the stellar dynamics of ultrafaint dwarf galaxies constrain the fraction of cosmological DM in ultralight wave DM, although the bounds depend on the modeling of small-scale structure~\cite{Irsic:2017yje, Kobayashi:2017jcf, Rogers:2020ltq, Marsh:2018zyw, Dalal:2022rmp}. 
For pulsar timing, a smaller local fraction only reduces the amplitude of the timing residual without changing the temporal profile, provided that the masses, $\Lambda$, and $z(0)$ are held fixed. 
The residual amplitude thus provides a probe of the local abundance of the interacting fields, complementary to the cosmological constraints from the Lyman-$\alpha$ forest.

The two fields exhibit opposite amplitude modulation, and the wave-envelope behavior is transferred to the oscillating gravitational potential $\Phi_a$ and the timing residual $\Delta\tau_E$.
The envelope modulation persists even for degenerate field masses, demonstrating its origin in the mixing interaction rather than the mass splitting.
The characteristic carrier period is $T = 2\pi/m \simeq 1.3\,{\rm yr}$, while the slow-envelope period is $T_s \simeq 22\, T \simeq 30\,{\rm yr}$.
Since the two fields exchange their amplitudes over half the slow-envelope period $T_s$ and the gravitational potential is symmetric under field exchange for degenerate masses, the envelope of $\Phi_a$ repeats with a period $T_s/2 \simeq 15\,{\rm yr}$.

In the timing residual $\Delta \tau_E$, not only the amplitude but also the center of the fast oscillations varies slowly with time, making the oscillations asymmetric about zero. 
The latter originates from a tiny, slowly varying component of the pressure. 
For degenerate masses, this component vanishes at leading order in the envelope approximation and arises only at higher order, so the center of $\Phi_a$ barely moves compared with its fast oscillations. In $\Delta\tau_E$, however, time integration enhances this component, and the center varies by an amplitude comparable to the fast oscillations.
The varying center is thus absent in the fields themselves and barely visible in $\Phi_a$, but becomes prominent in the timing residual.
For degenerate masses, the slowly varying center and the amplitude modulation appear in the frequency domain as a low-frequency component at $2\omega_s$ and sidebands around the main peak near $2m$, respectively.

Amplitude modulation can also arise from the beating of two noninteracting fields with slightly different masses.
For $\Lambda = 0$, the pressure has no cross term between the two fields, so $\Phi_a$ is a superposition of two harmonic oscillations at $2m_\phi$ and $2m_\chi$ whose beating modulates only the amplitude, leaving the oscillations centered at zero.
Its spectrum thus consists of two lines without a low-frequency component.
In contrast, the mixing interaction generates a slowly varying center of the oscillations and the associated low-frequency component, which distinguish the interaction-induced waveform from ordinary beating.

\begin{figure}[tb]
    \centering
    \includegraphics[width=0.45\textwidth]{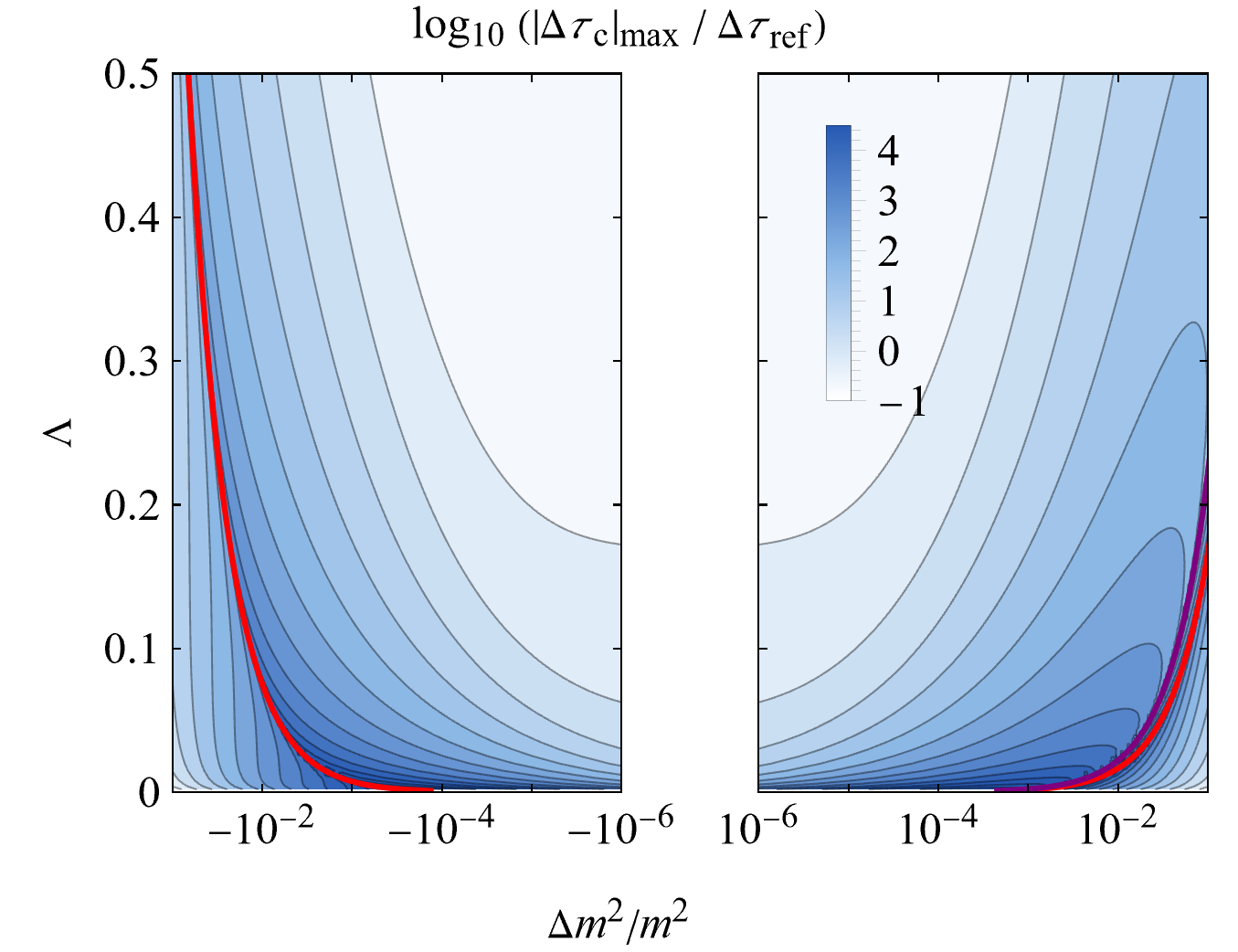}
    \caption{
    Amplitude of the slowly varying center of the Earth term, $|\Delta\tau_c|_{\rm max}$, normalized by $\Delta \tau_{\rm ref}$, in the plane of $\Delta m^2/m^2$ and $\Lambda$ for $\Delta m^2<0$ (left) and $\Delta m^2>0$ (right), computed in the envelope approximation.
    The red and purple lines are the same as in Fig.~\ref{fig:za_ws_contour}.
    }
    \label{fig:center}
\end{figure}

Figure~\ref{fig:center} shows the amplitude of the varying center of $\Delta\tau_E$, denoted by $|\Delta\tau_c|_{\rm max}$, in the plane of $\Delta m^2/m^2$ and $\Lambda$ in the envelope approximation.
The other parameters are the same as in Fig.~\ref{fig:PTAsignal}.
The orange regions in Fig.~\ref{fig:za_ws_contour} are not shown here.
Averaging Eq.~\eqref{eq:PVint_Relation} over the fast oscillations gives the center of the pressure oscillation as that of $V_{\rm int}$, which is proportional to $\lambda N^2 (1-z^2)(2+\cos\psi)$.
For degenerate masses, this is constant by Eq.~\eqref{eq:const}, so the slowly varying center vanishes at leading order. 
The remaining higher-order varying center is comparable to the fast oscillations in $\Delta\tau_E$ for the benchmark.
Figure~\ref{fig:center} includes both the contribution from the mass splitting and the higher-order contribution that remains for degenerate masses, evaluated along numerical solutions of Eq.~\eqref{eq:EoMapproxi}.
The higher-order contribution dominates only near the inner edges at larger $\Lambda$.

A nonzero mass splitting adds the last term in Eq.~\eqref{eq:const}, so the center of the pressure oscillation varies in proportion to $\Delta m^2 (z(t)-\langle z\rangle )$ and oscillates at $\omega_s$.
The three time integrations from the pressure to the Earth-term timing residual enhance the slowly varying center relative to the rapid oscillations by $(m/\omega_s)^3$, giving
\begin{align}
\frac{|\Delta\tau_c|_{\rm max}}{\Delta\tau_{\rm ref}} \simeq \frac{|\Delta m^2|}{m^2}\,|z_a| \left(\frac{m}{\omega_s}\right)^3 ,
\label{eq:taucmax}
\end{align}
away from the critical boundaries, when the mass-splitting contribution dominates.
With $\omega_s \ll m$, the varying center can exceed the amplitude of the fast oscillations by orders of magnitude.
However, a smaller $\omega_s$ also lengthens the slow period, which may then exceed the observation span.
$|\Delta\tau_c|_{\rm max}$ grows near
the critical boundaries of the envelope dynamics, where $\omega_s$ vanishes, and decreases toward zero as $\Lambda \to 0$ below them.
Where $\omega_s \lesssim m v_{\rm DM}$, the spatial gradients can become relevant for the slowly varying center, and Fig.~\ref{fig:center} is less accurate there.
This occurs near the lower inner corners of the two panels and in narrow bands close to the critical boundaries.

\begin{figure}[tb]
    \centering
    \includegraphics[width=0.48\textwidth]{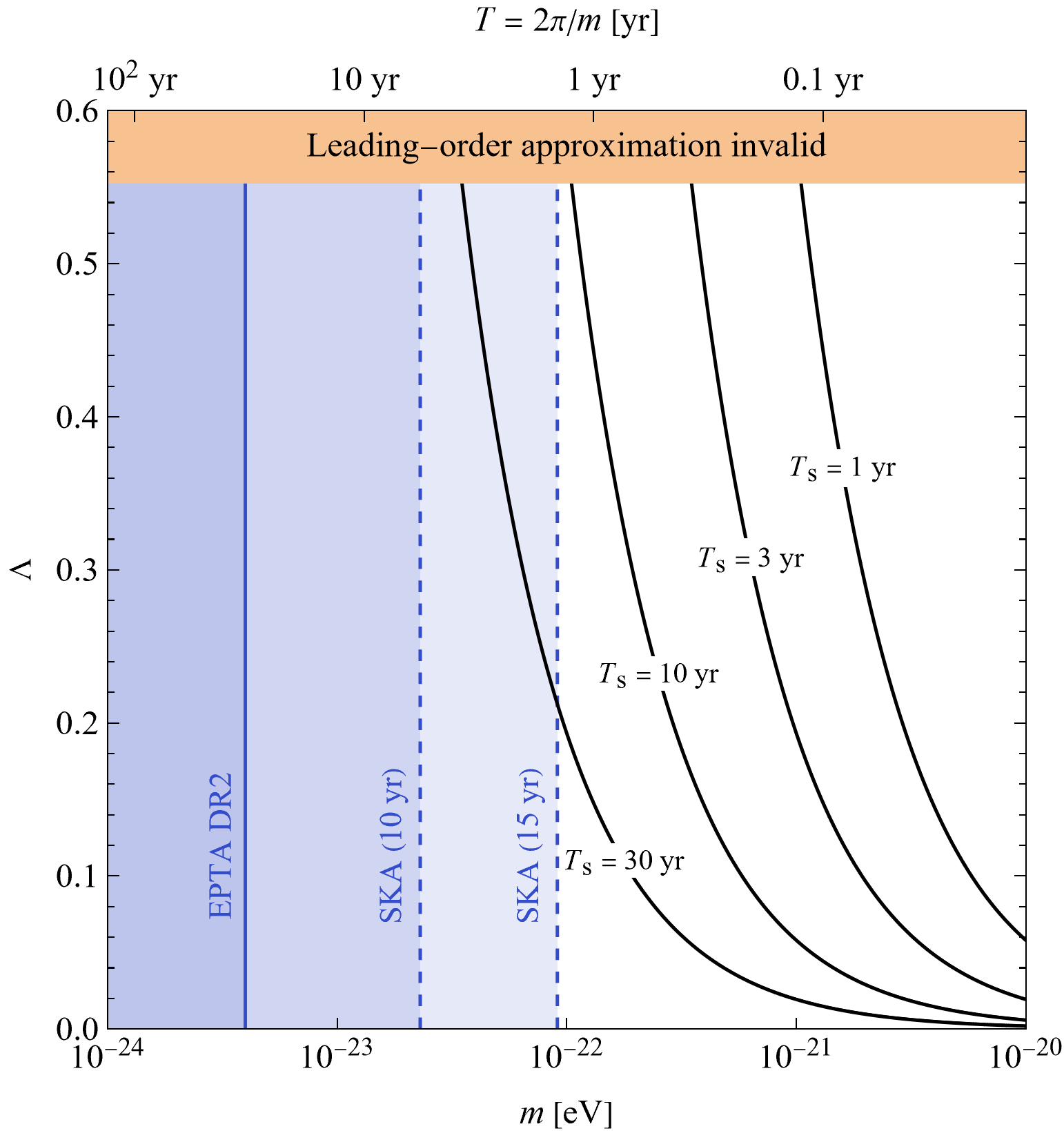}
    \caption{
    Slow-envelope period $T_s$ in the $(m, \Lambda)$ plane. 
    The envelope of $\Phi_a$ and $\Delta\tau_E$ repeats with a period of $T_s/2$.
    The upper axis gives the field oscillation period $T = 2\pi/m$.
    The other inputs are the same as in Fig.~\ref{fig:PTAsignal}.
    For comparison, the shaded vertical bands indicate the mass ranges for a single noninteracting field constrained by the EPTA second data release~\cite{EuropeanPulsarTimingArray:2023egv} and projected for the 10-year~\cite{Khmelnitsky:2013lxt} and 15-year SKA forecasts~\cite{Unal:2022ooa}.
    In the orange region, the leading-order envelope approximation deviates from the full numerical solution by more than 5\%.
    }
    \label{fig:sensitivity}
\end{figure}

Figure~\ref{fig:sensitivity} shows the slow-envelope period $T_s$ in the $(m, \Lambda)$ plane, with the other inputs the same as in Fig.~\ref{fig:PTAsignal}.
For degenerate masses and the same initial conditions, the leading-order envelope approximation gives the same modulation amplitude $|z_a| = z(0)$ for all nonzero $\Lambda$, while the slow-envelope period increases as $\Lambda$ decreases,
\begin{equation}
T_s \simeq 30\,{\rm yr}
\left(\frac{0.2}{\Lambda}\right)
\left(\frac{10^{-22}\,{\rm eV}}{m}\right).
\end{equation}
The envelope period can therefore lie on year-to-decade timescales even when the underlying field oscillations are much faster.
For $\Lambda \gtrsim 0.55$ (orange region), the leading-order envelope approximation is no longer accurate, although the amplitude exchange persists in the full solution at moderately larger $\Lambda$.

The absolute amplitude of the oscillating gravitational potential scales as $|\Phi_a|_{\max} \simeq \pi G\rho_{\rm DM}/m^2$ at leading order when the two fields account for the full local DM density.
For comparison, we indicate the mass ranges for $\rho_{\rm DM} = 0.3$ GeV/cm$^3$ constrained by the European Pulsar Timing Array (EPTA)~\cite{EuropeanPulsarTimingArray:2023egv} and those projected for the Square Kilometre Array (SKA)~\cite{Janssen:2014dka}.
The EPTA second data release constrains 
$10^{-24} \lesssim m \lesssim 4\times10^{-24}$ eV~\cite{EuropeanPulsarTimingArray:2023egv}.
The 10-year SKA forecast covers $m \lesssim 2.3\times10^{-23}\,\mathrm{eV}$~\cite{Khmelnitsky:2013lxt}, whereas the 15-year forecast extends the reach to approximately $10^{-22}\,\mathrm{eV}$~\cite{Unal:2022ooa}.
These ranges approximately correspond to $\Delta\tau_{\rm ref}(m) \gtrsim \Delta\tau_{\rm lim}$, with $\Delta\tau_{\rm lim}$ the timing sensitivity of each array.
These mass ranges shift toward lower masses for a subdominant fraction.
The limited sensitivity, even for the full local DM density, is common to standard PTA searches.
The shaded bands assume a single noninteracting field and do not directly apply to the interacting waveform.

For the interacting fields, the envelope modulation and the varying center are accessible when
\begin{align}
\Delta\tau_{\rm ref} \gtrsim \Delta\tau_{\rm lim} \;\; \text{and} \;\; |\Delta\tau_c|_{\max} \gtrsim \Delta\tau_{\rm lim},
\end{align}
respectively, with $T_s \lesssim T_{\rm obs}$ for the observation span $T_{\rm obs}$.
The first condition ensures that the variation of the fast-oscillation amplitude, an order-unity fraction of $\Delta\tau_{\rm ref}$, can be detected.
For nondegenerate masses, Eqs.~\eqref{eq:tau_ref} and \eqref{eq:taucmax} give
\begin{equation}
|\Delta\tau_c|_{\max} \simeq 50\,{\rm ns}\,
\frac{|\Delta m^2|}{m^2}\,|z_a|
\left(\frac{\rho}{0.3\,{\rm GeV/cm^3}}\right)
\left(\frac{T_s}{15\,{\rm yr}}\right)^{3},
\end{equation}
which depends on $m$ only through $T_s$, at fixed $\Delta m^2/m^2$, $\Lambda$, and $z(0)$.
Since a sufficiently large mass splitting suppresses the amplitude exchange, the factor $(|\Delta m^2|/m^2)\,|z_a|$ can reach at most about $0.2\Lambda$.
For $T_s \lesssim T_{\rm obs}$, this estimate suggests that the varying center stays below the EPTA sensitivity.
The 15-year SKA forecast, however, leaves open the possibility of detecting the varying center even beyond the shaded mass ranges, where $\Delta\tau_{\rm ref}<\Delta\tau_{\rm lim}\lesssim|\Delta\tau_c|_{\max}$.
This comparison assumes that the same $\Delta\tau_{\rm lim}$ applies at the lower frequency of the varying center, where the noise and the timing-model fit discussed below become more important.

A 15-year observation span covers about one envelope cycle $T_s/2$ of the timing residual in our benchmark.
For shorter spans, a partial envelope cycle still appears as a gradual change in the amplitude of the fast oscillations, whereas the varying center over such spans is largely absorbed by the timing-model fit.
The pulsar timing model includes the spin frequency and spin-down of each pulsar, whose fit removes any quadratic trend in the timing residuals~\cite{Hobbs:2006tempo2, vanHaasteren:2013}.
Since the varying center has a period comparable to the observation span, the part of it that resembles a quadratic trend over the span is absorbed by this fit.
The absorbed fraction decreases as the observation span becomes longer than the period of the varying center, so that longer timing data retain most of the slowly varying center.
When the mass-splitting contribution dominates, the center varies with the full period $T_s$ and can be largely absorbed by the timing fit if only a small part of that cycle is observed.
As with other low-frequency signals in PTAs, the slowly varying center also competes with intrinsic pulsar red noise~\cite{Lentati:2016ygu, NANOGrav:2023noise} and with the gravitational-wave background~\cite{NANOGrav:2023gor}.
However, the Earth term produces a monopole correlation across pulsars, which differs from both but is shared with clock errors~\cite{Tiburzi:2016}.

The mean pressure induced by the interaction may modify the cosmological evolution, which can be avoided by a late activation of the coupling, as discussed in the previous section.
The mean pressure may exceed the gravitational binding of the halo, causing the interacting component to gradually disperse from it.
The dispersal across the halo is expected to proceed over a timescale much longer than those relevant to pulsar timing observations, so that the local field configuration remains nearly unchanged during the observation.
The present analysis of the Earth-term signal thus describes the homogeneous temporal dynamics within this dispersal stage, provided that the coupling has been activated sufficiently recently.
For a subdominant interacting component constituting only a fraction of the local DM density, its impact on the halo itself is further suppressed, although this does not prevent the dispersal of the component itself.
These considerations, together with the subsequent spatial evolution, require dedicated modeling, which we leave for future work. 
The spatial structure of multiple interacting wave DM fields in halos has been studied further in Refs.~\cite{Guo:2020tla, Huang:2022ffc, Glennon:2023jsp, Mirasola:2024pmw}.

Spatial perturbations of the fields can also grow through the interaction, so the homogeneous configuration does not persist indefinitely.
The oscillating mixing term periodically modulates the effective mass of the field perturbations, as in parametric resonance~\cite{Kofman:1994rk, Kofman:1997yn, Greene:1997fu} or the self-resonance of oscillating axion fields~\cite{Greene:1998pb, Soda:2017dsu, Fukunaga:2019unq, Arvanitaki:2019rax, Co:2020dya, Nakayama:2021avl}.
This modulation amplifies the modes in a narrow band of momenta set by the mixing strength.
The modes in this band grow by a factor of a few over each envelope period.
This band lies far above the typical momentum $m v_{\rm DM}$ in the halo, so the existing inhomogeneities of the halo are not amplified.
The initial perturbations in the band can instead be strongly suppressed, and their growth remains limited over pulsar timing observation spans.
Hence, the homogeneous configuration lasts for a finite number of envelope periods, depending on the initial perturbations.
This finite duration strengthens the requirement of a recent activation of the coupling.
Within this duration, the homogeneous description of the envelope and the varying center remains valid.

The homogeneous treatment above neglects the velocity dispersion of DM in the halo, which randomizes the field amplitudes and phases over the coherence time $t_{\rm coh} \sim 2\pi/(m v_{\rm DM}^2)$.
The interference of modes with different velocities generates a stochastic slow component in the timing residuals, which extends PTA sensitivity to higher masses~\cite{Kim:2023kyy, Eberhardt:2024ocm, Dror:2025nvg, Gan:2025icr, Foster:2026mvs}.
In the mass range considered here, the coherence time for $v_{\rm DM} \sim 10^{-3}$ exceeds the envelope periods shown in Fig.~\ref{fig:sensitivity} by many orders of magnitude.
The dephasing by the velocity dispersion is thus negligible over many cycles of the amplitude exchange.

\section{Summary and Outlook}

We study the pulsar timing signals from two ultralight wave DM scalar fields with a quartic mixing interaction, based on their local dynamics at the present epoch.
Through this interaction, the two fields periodically exchange their oscillation amplitudes, and the oscillating pressure carries this modulation into the gravitational potential.
In the pulsar timing residual, the modulation appears as a slowly varying envelope, together with a varying center of the oscillations that is absent in the fields themselves but enhanced by the time integration.
Unlike the beating of noninteracting fields, both features arise even for degenerate masses.
The temporal structure of the gravitational signal provides a distinct signature of interactions among wave DM fields in pulsar timing.
Extending the analysis to other interactions among wave DM fields, to their spatial evolution in the halo, to the activation of the coupling, and to a dedicated search in pulsar timing data would further clarify the viability and observational prospects of this signature.

\bigskip
\begin{acknowledgments} 
We thank Donghee Lee for suggesting an alternative mechanism for the late activation of the coupling.
This work was supported in part by the National Research Foundation of Korea (RS-2024-00352537) and in part by the KAIST-KIAS Joint Research Program (N11260058).
\end{acknowledgments}

\bibliography{ref}

@article{Hui:2021tkt,
    author = "Hui, Lam",
    title = "{Wave Dark Matter}",
    eprint = "2101.11735",
    archivePrefix = "arXiv",
    primaryClass = "astro-ph.CO",
    doi = "10.1146/annurev-astro-120920-010024",
    journal = "Ann. Rev. Astron. Astrophys.",
    volume = "59",
    pages = "247--289",
    year = "2021"
}

@article{Ferreira:2020fam,
    author = "Ferreira, Elisa G. M.",
    title = "{Ultra-light dark matter}",
    eprint = "2005.03254",
    archivePrefix = "arXiv",
    primaryClass = "astro-ph.CO",
    doi = "10.1007/s00159-021-00135-6",
    journal = "Astron. Astrophys. Rev.",
    volume = "29",
    number = "1",
    pages = "7",
    year = "2021"
}

@article{Hui:2016ltb,
    author = "Hui, Lam and Ostriker, Jeremiah P. and Tremaine, Scott and Witten, Edward",
    title = "{Ultralight scalars as cosmological dark matter}",
    eprint = "1610.08297",
    archivePrefix = "arXiv",
    primaryClass = "astro-ph.CO",
    doi = "10.1103/PhysRevD.95.043541",
    journal = "Phys. Rev. D",
    volume = "95",
    number = "4",
    pages = "043541",
    year = "2017"
}

@article{Hu:2000ke,
    author = "Hu, Wayne and Barkana, Rennan and Gruzinov, Andrei",
    title = "{Cold and fuzzy dark matter}",
    eprint = "astro-ph/0003365",
    archivePrefix = "arXiv",
    doi = "10.1103/PhysRevLett.85.1158",
    journal = "Phys. Rev. Lett.",
    volume = "85",
    pages = "1158--1161",
    year = "2000"
}

@article{Oh:2010ea,
    author = "Oh, Se-Heon and de Blok, W. J. G. and Brinks, Elias and Walter, Fabian and Kennicutt, Jr, Robert C.",
    title = "{Dark and luminous matter in THINGS dwarf galaxies}",
    eprint = "1011.0899",
    archivePrefix = "arXiv",
    primaryClass = "astro-ph.CO",
    doi = "10.1088/0004-6256/141/6/193",
    journal = "Astron. J.",
    volume = "141",
    pages = "193",
    year = "2011"
}

@article{Schive:2014dra,
    author = "Schive, Hsi-Yu and Chiueh, Tzihong and Broadhurst, Tom",
    title = "{Cosmic Structure as the Quantum Interference of a Coherent Dark Wave}",
    eprint = "1406.6586",
    archivePrefix = "arXiv",
    primaryClass = "astro-ph.GA",
    doi = "10.1038/nphys2996",
    journal = "Nature Phys.",
    volume = "10",
    pages = "496--499",
    year = "2014"
}

@article{Baldeschi:1983mq,
    author = "Baldeschi, M. R. and Ruffini, R. and Gelmini, G. B.",
    title = "{ON MASSIVE FERMIONS AND BOSONS IN GALACTIC HALOS}",
    doi = "10.1016/0370-2693(83)90688-3",
    journal = "Phys. Lett. B",
    volume = "122",
    pages = "221--224",
    year = "1983"
}

@article{Turner:1983he,
    author = "Turner, Michael S.",
    title = "{Coherent Scalar Field Oscillations in an Expanding Universe}",
    reportNumber = "EFI-83-29-CHICAGO",
    doi = "10.1103/PhysRevD.28.1243",
    journal = "Phys. Rev. D",
    volume = "28",
    pages = "1243",
    year = "1983"
}

@article{Sin:1992bg,
    author = "Sin, Sang-Jin",
    title = "{Late time cosmological phase transition and galactic halo as Bose liquid}",
    eprint = "hep-ph/9205208",
    archivePrefix = "arXiv",
    reportNumber = "UFIFT-HEP-92-11",
    doi = "10.1103/PhysRevD.50.3650",
    journal = "Phys. Rev. D",
    volume = "50",
    pages = "3650--3654",
    year = "1994"
}

@article{Peccei:1977hh,
    author = "Peccei, R. D. and Quinn, Helen R.",
    title = "{CP Conservation in the Presence of Instantons}",
    reportNumber = "ITP-568-STANFORD",
    doi = "10.1103/PhysRevLett.38.1440",
    journal = "Phys. Rev. Lett.",
    volume = "38",
    pages = "1440--1443",
    year = "1977"
}

@article{Weinberg:1977ma,
    author = "Weinberg, Steven",
    title = "{A New Light Boson?}",
    reportNumber = "HUTP-77/A074",
    doi = "10.1103/PhysRevLett.40.223",
    journal = "Phys. Rev. Lett.",
    volume = "40",
    pages = "223--226",
    year = "1978"
}

@article{Wilczek:1977pj,
    author = "Wilczek, Frank",
    title = "{Problem of Strong  $P$  and  $T$  Invariance in the Presence of Instantons}",
    reportNumber = "Print-77-0939 (COLUMBIA)",
    doi = "10.1103/PhysRevLett.40.279",
    journal = "Phys. Rev. Lett.",
    volume = "40",
    pages = "279--282",
    year = "1978"
}

@article{Arias:2012az,
    author = "Arias, Paola and Cadamuro, Davide and Goodsell, Mark and Jaeckel, Joerg and Redondo, Javier and Ringwald, Andreas",
    title = "{WISPy Cold Dark Matter}",
    eprint = "1201.5902",
    archivePrefix = "arXiv",
    primaryClass = "hep-ph",
    reportNumber = "DESY-11-226, MPP-2011-140, CERN-PH-TH-2011-323, IPPP-11-80, DCPT-11-160",
    doi = "10.1088/1475-7516/2012/06/013",
    journal = "JCAP",
    volume = "06",
    pages = "013",
    year = "2012"
}

@article{Irsic:2017yje,
    author = "Ir{\v{s}}i{\v{c}}, Vid and Viel, Matteo and Haehnelt, Martin G. and Bolton, James S. and Becker, George D.",
    title = "{First constraints on fuzzy dark matter from Lyman-$\alpha$ forest data and hydrodynamical simulations}",
    eprint = "1703.04683",
    archivePrefix = "arXiv",
    primaryClass = "astro-ph.CO",
    doi = "10.1103/PhysRevLett.119.031302",
    journal = "Phys. Rev. Lett.",
    volume = "119",
    number = "3",
    pages = "031302",
    year = "2017"
}

@article{Kobayashi:2017jcf,
    author = "Kobayashi, Takeshi and Murgia, Riccardo and De Simone, Andrea and Ir{\v{s}}i{\v{c}}, Vid and Viel, Matteo",
    title = "{Lyman-$\alpha$ constraints on ultralight scalar dark matter: Implications for the early and late universe}",
    eprint = "1708.00015",
    archivePrefix = "arXiv",
    primaryClass = "astro-ph.CO",
    reportNumber = "SISSA-33-2017-FISI",
    doi = "10.1103/PhysRevD.96.123514",
    journal = "Phys. Rev. D",
    volume = "96",
    number = "12",
    pages = "123514",
    year = "2017"
}

@article{Rogers:2020ltq,
    author = "Rogers, Keir K. and Peiris, Hiranya V.",
    title = "{Strong Bound on Canonical Ultralight Axion Dark Matter from the Lyman-Alpha Forest}",
    eprint = "2007.12705",
    archivePrefix = "arXiv",
    primaryClass = "astro-ph.CO",
    doi = "10.1103/PhysRevLett.126.071302",
    journal = "Phys. Rev. Lett.",
    volume = "126",
    number = "7",
    pages = "071302",
    year = "2021"
}

@article{VanTilburg:2015oza,
    author = "Van Tilburg, Ken and Leefer, Nathan and Bougas, Lykourgos and Budker, Dmitry",
    title = "{Search for ultralight scalar dark matter with atomic spectroscopy}",
    eprint = "1503.06886",
    archivePrefix = "arXiv",
    primaryClass = "physics.atom-ph",
    doi = "10.1103/PhysRevLett.115.011802",
    journal = "Phys. Rev. Lett.",
    volume = "115",
    number = "1",
    pages = "011802",
    year = "2015"
}

@article{Arvanitaki:2016fyj,
    author = "Arvanitaki, Asimina and Graham, Peter W. and Hogan, Jason M. and Rajendran, Surjeet and Van Tilburg, Ken",
    title = "{Search for light scalar dark matter with atomic gravitational wave detectors}",
    eprint = "1606.04541",
    archivePrefix = "arXiv",
    primaryClass = "hep-ph",
    doi = "10.1103/PhysRevD.97.075020",
    journal = "Phys. Rev. D",
    volume = "97",
    number = "7",
    pages = "075020",
    year = "2018"
}

@article{Kennedy:2020bac,
    author = "Kennedy, Colin J. and Oelker, Eric and Robinson, John M. and Bothwell, Tobias and Kedar, Dhruv and Milner, William R. and Marti, G. Edward and Derevianko, Andrei and Ye, Jun",
    title = "{Precision Metrology Meets Cosmology: Improved Constraints on Ultralight Dark Matter from Atom-Cavity Frequency Comparisons}",
    eprint = "2008.08773",
    archivePrefix = "arXiv",
    primaryClass = "physics.atom-ph",
    doi = "10.1103/PhysRevLett.125.201302",
    journal = "Phys. Rev. Lett.",
    volume = "125",
    number = "20",
    pages = "201302",
    year = "2020"
}

@article{Kobayashi:2022vsf,
    author = "Kobayashi, Takumi and others",
    title = "{Search for Ultralight Dark Matter from Long-Term Frequency Comparisons of Optical and Microwave Atomic Clocks}",
    eprint = "2212.05721",
    archivePrefix = "arXiv",
    primaryClass = "physics.atom-ph",
    doi = "10.1103/PhysRevLett.129.241301",
    journal = "Phys. Rev. Lett.",
    volume = "129",
    number = "24",
    pages = "241301",
    year = "2022"
}

@article{Filzinger:2023qqh,
    author = "Filzinger, Melina and Caddell, Ashlee R. and Jani, Dhruv and Steinel, Martin and Giani, Leonardo and Huntemann, Nils and Roberts, Benjamin M.",
    title = "{Ultralight Dark Matter Search with Space-Time Separated Atomic Clocks and Cavities}",
    eprint = "2312.13723",
    archivePrefix = "arXiv",
    primaryClass = "hep-ph",
    doi = "10.1103/PhysRevLett.134.031001",
    journal = "Phys. Rev. Lett.",
    volume = "134",
    number = "3",
    pages = "031001",
    year = "2025"
}

@article{Berlin:2016woy,
    author = "Berlin, Asher",
    title = "{Neutrino Oscillations as a Probe of Light Scalar Dark Matter}",
    eprint = "1608.01307",
    archivePrefix = "arXiv",
    primaryClass = "hep-ph",
    doi = "10.1103/PhysRevLett.117.231801",
    journal = "Phys. Rev. Lett.",
    volume = "117",
    number = "23",
    pages = "231801",
    year = "2016"
}

@article{Krnjaic:2017zlz,
    author = "Krnjaic, Gordan and Machado, Pedro A. N. and Necib, Lina",
    title = "{Distorted neutrino oscillations from time varying cosmic fields}",
    eprint = "1705.06740",
    archivePrefix = "arXiv",
    primaryClass = "hep-ph",
    reportNumber = "FERMILAB-PUB-17-136-PPD, MIT-CTP-4908",
    doi = "10.1103/PhysRevD.97.075017",
    journal = "Phys. Rev. D",
    volume = "97",
    number = "7",
    pages = "075017",
    year = "2018"
}

@article{Huang:2021kam,
    author = "Huang, Guo-yuan and Nath, Newton",
    title = "{Neutrino meets ultralight dark matter: 0\ensuremath{\nu}\ensuremath{\beta}\ensuremath{\beta} decay and cosmology}",
    eprint = "2111.08732",
    archivePrefix = "arXiv",
    primaryClass = "hep-ph",
    doi = "10.1088/1475-7516/2022/05/034",
    journal = "JCAP",
    volume = "05",
    number = "05",
    pages = "034",
    year = "2022"
}

@article{Dev:2022bae,
    author = "Dev, Abhish and Krnjaic, Gordan and Machado, Pedro and Ramani, Harikrishnan",
    title = "{Constraining feeble neutrino interactions with ultralight dark matter}",
    eprint = "2205.06821",
    archivePrefix = "arXiv",
    primaryClass = "hep-ph",
    reportNumber = "FERMILAB-PUB-22-263-T",
    doi = "10.1103/PhysRevD.107.035006",
    journal = "Phys. Rev. D",
    volume = "107",
    number = "3",
    pages = "035006",
    year = "2023"
}

@article{Losada:2022uvr,
    author = "Losada, Marta and Nir, Yosef and Perez, Gilad and Savoray, Inbar and Shpilman, Yogev",
    title = "{Parametric resonance in neutrino oscillations induced by ultra-light dark matter and implications for KamLAND and JUNO}",
    eprint = "2205.09769",
    archivePrefix = "arXiv",
    primaryClass = "hep-ph",
    doi = "10.1007/JHEP03(2023)032",
    journal = "JHEP",
    volume = "03",
    pages = "032",
    year = "2023"
}

@article{ChoeJo:2023ffp,
    author = "ChoeJo, YeolLin and Kim, Yechan and Lee, Hye-Sung",
    title = "{Dirac-Majorana neutrino type oscillation induced by a wave dark matter}",
    eprint = "2305.16900",
    archivePrefix = "arXiv",
    primaryClass = "hep-ph",
    doi = "10.1103/PhysRevD.108.095028",
    journal = "Phys. Rev. D",
    volume = "108",
    number = "9",
    pages = "095028",
    year = "2023"
}

@article{Martinez-Mirave:2024dmw,
    author = "Mart\'\i{}nez-Mirav\'e, Pablo and Perez-Gonzalez, Yuber F. and Sen, Manibrata",
    title = "{Effects of neutrino-ultralight dark matter interaction on the cosmic neutrino background}",
    eprint = "2406.01682",
    archivePrefix = "arXiv",
    primaryClass = "hep-ph",
    reportNumber = "IPPP/24/28",
    doi = "10.1103/PhysRevD.110.055005",
    journal = "Phys. Rev. D",
    volume = "110",
    number = "5",
    pages = "055005",
    year = "2024"
}

@article{Kim:2025xum,
    author = "Kim, Yechan and Lee, Hye-Sung",
    title = "{Oscillating scalar potential and its implications for cosmic neutrino background searches}",
    eprint = "2503.04949",
    archivePrefix = "arXiv",
    primaryClass = "hep-ph",
    doi = "10.1007/JHEP07(2025)269",
    journal = "JHEP",
    volume = "07",
    pages = "269",
    year = "2025"
}

@article{Cheek:2025kks,
    author = "Cheek, Andrew and Visinelli, Luca and Zhang, Hong-Yi",
    title = "{Testing the Dark Origin of Neutrino Masses with Oscillation Experiments}",
    eprint = "2503.08439",
    archivePrefix = "arXiv",
    primaryClass = "hep-ph",
    doi = "10.1103/wyns-m4y5",
    journal = "Phys. Rev. Lett.",
    volume = "135",
    number = "3",
    pages = "031801",
    year = "2025"
}

@article{FTAiroldi:2026hmu,
    author = "F. T. Airoldi, Lua and Alves, Gustavo F. S. and Machado, Pedro A. N. and Vander Griend, Peter",
    title = "{Open system approach to neutrinos propagating in an ultralight scalar background}",
    eprint = "2603.02382",
    archivePrefix = "arXiv",
    primaryClass = "hep-ph",
    reportNumber = "FERMILAB-PUB-26-0099-T",
    doi = "10.1103/rh5j-fvry",
    journal = "Phys. Rev. D",
    volume = "114",
    number = "1",
    pages = "015043",
    year = "2026"
}

@article{Chathirathas:2026bgu,
    author = "Chathirathas, Kierthika and Chatterjee, Sabya Sachi and Schwetz, Thomas",
    title = "{Oscillating Neutrinos vs. Oscillating Scalars: Constraining Scalar Dark Matter-Induced Neutrino Mass}",
    eprint = "2608.06460",
    archivePrefix = "arXiv",
    primaryClass = "hep-ph",
    month = "8",
    year = "2026"
}

@article{Hees:2018fpg,
    author = "Hees, Aur{\'e}lien and Minazzoli, Olivier and Savalle, Etienne and Stadnik, Yevgeny V. and Wolf, Peter",
    title = "{Violation of the equivalence principle from light scalar dark matter}",
    eprint = "1807.04512",
    archivePrefix = "arXiv",
    primaryClass = "gr-qc",
    doi = "10.1103/PhysRevD.98.064051",
    journal = "Phys. Rev. D",
    volume = "98",
    number = "6",
    pages = "064051",
    year = "2018"
}

@article{Guo:2022vxr,
    author = "Guo, Jinhui and He, Yuxuan and Liu, Jia and Wang, Xiao-Ping and Xie, Ke-Pan",
    title = "{Unveiling time-varying signals of ultralight bosonic dark matter at collider and beam dump experiments}",
    eprint = "2206.14221",
    archivePrefix = "arXiv",
    primaryClass = "hep-ph",
    doi = "10.1038/s42005-023-01350-6",
    journal = "Commun. Phys.",
    volume = "6",
    number = "1",
    pages = "225",
    year = "2023"
}

@article{ChoeJo:2025hoc,
    author = "ChoeJo, YeolLin and Kim, Yechan and Lee, Hye-Sung and Lee, Jiheon and Yi, Jaeok",
    title = "{BCS superconductivity in the presence of wave dark matter}",
    eprint = "2509.22892",
    archivePrefix = "arXiv",
    primaryClass = "hep-ph",
    month = "9",
    year = "2025"
}

@article{ChoeJo:2023cnx,
    author = "ChoeJo, YeolLin and Enomoto, Kazuki and Kim, Yechan and Lee, Hye-Sung",
    title = "{Second leptogenesis: Unraveling the baryon-lepton asymmetry discrepancy}",
    eprint = "2311.16672",
    archivePrefix = "arXiv",
    primaryClass = "hep-ph",
    doi = "10.1007/JHEP03(2024)003",
    journal = "JHEP",
    volume = "03",
    pages = "003",
    year = "2024"
}

@article{ChoeJo:2024wqr,
    author = "ChoeJo, YeolLin and Enomoto, Kazuki and Kim, Yechan and Lee, Hye-Sung",
    title = "{Refined approaches in second leptogenesis for the baryon-lepton asymmetry~discrepancy}",
    eprint = "2406.19694",
    archivePrefix = "arXiv",
    primaryClass = "hep-ph",
    doi = "10.1103/PhysRevD.111.055026",
    journal = "Phys. Rev. D",
    volume = "111",
    number = "5",
    pages = "055026",
    year = "2025"
}

@article{Plestid:2024kyy,
    author = "Plestid, Ryan and Tevosyan, Sophia",
    title = "{The cosmology of ultralight scalar dark matter coupled to right-handed neutrinos}",
    eprint = "2409.17396",
    archivePrefix = "arXiv",
    primaryClass = "hep-ph",
    reportNumber = "CALT-TH/035",
    doi = "10.1007/JHEP07(2025)012",
    journal = "JHEP",
    volume = "07",
    pages = "012",
    year = "2025"
}

@article{Bertolez-Martinez:2025pgm,
    author = "Bert{\'o}lez-Mart{\'\i}nez, Toni and L{\'o}pez-Sarri{\'o}n, Justo and Salvado, Jordi",
    title = "{BBN bounds on neutrinophilic ultralight Dark Matter}",
    eprint = "2509.22867",
    archivePrefix = "arXiv",
    primaryClass = "hep-ph",
    doi = "10.1088/1475-7516/2026/02/039",
    journal = "JCAP",
    volume = "02",
    pages = "039",
    year = "2026"
}

@article{Khmelnitsky:2013lxt,
    author = "Khmelnitsky, Andrei and Rubakov, Valery",
    title = "{Pulsar timing signal from ultralight scalar dark matter}",
    eprint = "1309.5888",
    archivePrefix = "arXiv",
    primaryClass = "astro-ph.CO",
    reportNumber = "LMU-ASC-66-13, INR-TH-2013-26",
    doi = "10.1088/1475-7516/2014/02/019",
    journal = "JCAP",
    volume = "02",
    pages = "019",
    year = "2014"
}

@article{Porayko:2014rfa,
    author = "Porayko, N. K. and Postnov, K. A.",
    title = "{Constraints on ultralight scalar dark matter from pulsar timing}",
    eprint = "1408.4670",
    archivePrefix = "arXiv",
    primaryClass = "astro-ph.CO",
    doi = "10.1103/PhysRevD.90.062008",
    journal = "Phys. Rev. D",
    volume = "90",
    number = "6",
    pages = "062008",
    year = "2014"
}

@article{Porayko:2018sfa,
    author = "Porayko, Nataliya K. and others",
    title = "{Parkes Pulsar Timing Array constraints on ultralight scalar-field dark matter}",
    eprint = "1810.03227",
    archivePrefix = "arXiv",
    primaryClass = "astro-ph.CO",
    doi = "10.1103/PhysRevD.98.102002",
    journal = "Phys. Rev. D",
    volume = "98",
    number = "10",
    pages = "102002",
    year = "2018"
}

@article{EuropeanPulsarTimingArray:2023egv,
    author = "Smarra, Clemente and others",
    collaboration = "European Pulsar Timing Array",
    title = "{Second Data Release from the European Pulsar Timing Array: Challenging the Ultralight Dark Matter Paradigm}",
    eprint = "2306.16228",
    archivePrefix = "arXiv",
    primaryClass = "astro-ph.HE",
    doi = "10.1103/PhysRevLett.131.171001",
    journal = "Phys. Rev. Lett.",
    volume = "131",
    number = "17",
    pages = "171001",
    year = "2023"
}

@article{Dror:2024con,
    author = "Dror, Jeff A. and Verner, Sarunas",
    title = "{New Method for the Astrometric Direct Detection of Ultralight Dark Matter}",
    eprint = "2406.03526",
    archivePrefix = "arXiv",
    primaryClass = "hep-ph",
    doi = "10.1103/PhysRevLett.134.111003",
    journal = "Phys. Rev. Lett.",
    volume = "134",
    number = "11",
    pages = "111003",
    year = "2025",
    note = "[Erratum: Phys.Rev.Lett. 135, 159901 (2025)]"
}

@article{Kim:2024xcr,
    author = "Kim, Hyungjin",
    title = "{Astrometric search for ultralight dark matter}",
    eprint = "2406.03539",
    archivePrefix = "arXiv",
    primaryClass = "hep-ph",
    reportNumber = "DESY-24-063",
    doi = "10.1103/PhysRevD.110.083031",
    journal = "Phys. Rev. D",
    volume = "110",
    number = "8",
    pages = "083031",
    year = "2024"
}

@article{NANOGrav:2023gor,
    author = "Agazie, Gabriella and others",
    collaboration = "NANOGrav",
    title = "{The NANOGrav 15 yr Data Set: Evidence for a Gravitational-wave Background}",
    eprint = "2306.16213",
    archivePrefix = "arXiv",
    primaryClass = "astro-ph.HE",
    doi = "10.3847/2041-8213/acdac6",
    journal = "Astrophys. J. Lett.",
    volume = "951",
    number = "1",
    pages = "L8",
    year = "2023"
}

@article{EPTA:2023fyk,
    author = "Antoniadis, J. and others",
    collaboration = "EPTA, InPTA",
    title = "{The second data release from the European Pulsar Timing Array - III. Search for gravitational wave signals}",
    eprint = "2306.16214",
    archivePrefix = "arXiv",
    primaryClass = "astro-ph.HE",
    doi = "10.1051/0004-6361/202346844",
    journal = "Astron. Astrophys.",
    volume = "678",
    pages = "A50",
    year = "2023"
}

@article{Xu:2023wog,
    author = "Xu, Heng and others",
    title = "{Searching for the Nano-Hertz Stochastic Gravitational Wave Background with the Chinese Pulsar Timing Array Data Release I}",
    eprint = "2306.16216",
    archivePrefix = "arXiv",
    primaryClass = "astro-ph.HE",
    doi = "10.1088/1674-4527/acdfa5",
    journal = "Res. Astron. Astrophys.",
    volume = "23",
    number = "7",
    pages = "075024",
    year = "2023"
}

@article{Kaplan:2022lmz,
    author = "Kaplan, David E. and Mitridate, Andrea and Trickle, Tanner",
    title = "{Constraining fundamental constant variations from ultralight dark matter with pulsar timing arrays}",
    eprint = "2205.06817",
    archivePrefix = "arXiv",
    primaryClass = "hep-ph",
    reportNumber = "CALT-TH-2022-019",
    doi = "10.1103/PhysRevD.106.035032",
    journal = "Phys. Rev. D",
    volume = "106",
    number = "3",
    pages = "035032",
    year = "2022"
}

@article{Wu:2024sgk,
    author = "Wu, Yu-Mei and Huang, Qing-Guo",
    title = "{Constraining ultralight scalar dark matter couplings with the European Pulsar Timing Array second data release}",
    eprint = "2411.02915",
    archivePrefix = "arXiv",
    primaryClass = "astro-ph.CO",
    doi = "10.1103/PhysRevD.111.063032",
    journal = "Phys. Rev. D",
    volume = "111",
    number = "6",
    pages = "063032",
    year = "2025"
}

@article{Gan:2025icr,
    author = "Gan, Xucheng and Kim, Hyungjin and Mitridate, Andrea",
    title = "{Probing quadratically coupled ultralight dark matter with pulsar timing arrays}",
    eprint = "2510.13945",
    archivePrefix = "arXiv",
    primaryClass = "hep-ph",
    reportNumber = "DESY-25-134",
    doi = "10.1103/15g1-gklx",
    journal = "Phys. Rev. D",
    volume = "113",
    number = "6",
    pages = "063034",
    year = "2026"
}

@article{Sarkar:2025tiy,
    author = "Sarkar, Pratick",
    title = "{Exploring ultralight dark matter self-coupling via the gravitational wave background}",
    eprint = "2504.19505",
    archivePrefix = "arXiv",
    primaryClass = "hep-ph",
    doi = "10.1088/1361-6471/ae9892",
    journal = "J. Phys. G",
    volume = "53",
    number = "8",
    pages = "085201",
    year = "2026"
}

@article{Brax:2025jzu,
    author = "Brax, Philippe and Valageas, Patrick",
    title = "{Testing scalar dark matter clumps with pulsar timing arrays}",
    eprint = "2506.08786",
    archivePrefix = "arXiv",
    primaryClass = "astro-ph.CO",
    doi = "10.1103/thhz-7xl7",
    journal = "Phys. Rev. D",
    volume = "112",
    number = "8",
    pages = "083548",
    year = "2025"
}

@article{Smarra:2024kvv,
    author = "Smarra, Clemente and others",
    title = "{Constraints on conformal ultralight dark matter couplings from the European Pulsar Timing Array}",
    eprint = "2405.01633",
    archivePrefix = "arXiv",
    primaryClass = "astro-ph.HE",
    doi = "10.1103/PhysRevD.110.043033",
    journal = "Phys. Rev. D",
    volume = "110",
    number = "4",
    pages = "043033",
    year = "2024"
}

@article{Guo:2019qgs,
    author = "Guo, Huai-Ke and Ma, Yingqi and Shu, Jing and Xue, Xiao and Yuan, Qiang and Zhao, Yue",
    title = "{Detecting dark photon dark matter with Gaia-like astrometry observations}",
    eprint = "1902.05962",
    archivePrefix = "arXiv",
    primaryClass = "hep-ph",
    doi = "10.1088/1475-7516/2019/05/015",
    journal = "JCAP",
    volume = "05",
    pages = "015",
    year = "2019"
}

@article{PPTA:2021uzb,
    author = "Xue, Xiao and others",
    collaboration = "PPTA",
    title = "{High-precision search for dark photon dark matter with the Parkes Pulsar Timing Array}",
    eprint = "2112.07687",
    archivePrefix = "arXiv",
    primaryClass = "hep-ph",
    doi = "10.1103/PhysRevResearch.4.L012022",
    journal = "Phys. Rev. Res.",
    volume = "4",
    number = "1",
    pages = "L012022",
    year = "2022"
}

@article{Nomura:2025jur,
    author = "Nomura, Kimihiro and Omiya, Hidetoshi and Tanaka, Takahiro",
    title = "{Signature of polarized ultralight vector dark matter in pulsar timing arrays}",
    eprint = "2508.07358",
    archivePrefix = "arXiv",
    primaryClass = "astro-ph.CO",
    reportNumber = "KUNS-3069",
    doi = "10.1103/sp5q-vkrg",
    journal = "Phys. Rev. D",
    volume = "112",
    number = "12",
    pages = "123524",
    year = "2025"
}

@article{An:2024axz,
    author = "An, Haipeng and Li, Tingyu and Shu, Jing and Wang, Xin and Xue, Xiao and Zhao, Yue",
    title = "{Dark Photon Dark Matter and Low-frequency Gravitational-wave Detection with Gaia-like Astrometry}",
    eprint = "2407.16488",
    archivePrefix = "arXiv",
    primaryClass = "hep-ph",
    reportNumber = "DESY-24-106",
    doi = "10.3847/1538-4357/ad89b9",
    journal = "Astrophys. J.",
    volume = "976",
    number = "2",
    pages = "247",
    year = "2024"
}

@article{Sun:2021yra,
    author = "Sun, Sichun and Yang, Xing-Yu and Zhang, Yun-Long",
    title = "{Pulsar timing residual induced by wideband ultralight dark matter with spin 0,1,2}",
    eprint = "2112.15593",
    archivePrefix = "arXiv",
    primaryClass = "astro-ph.CO",
    doi = "10.1103/PhysRevD.106.066006",
    journal = "Phys. Rev. D",
    volume = "106",
    number = "6",
    pages = "066006",
    year = "2022"
}

@article{Yamamoto:2025pkk,
    author = "Yamamoto, Shun and Asada, Hideki",
    title = "{Can we hear beats with pulsar timing arrays?}",
    eprint = "2501.13450",
    archivePrefix = "arXiv",
    primaryClass = "gr-qc",
    doi = "10.1088/1475-7516/2025/10/058",
    journal = "JCAP",
    volume = "10",
    pages = "058",
    year = "2025"
}

@article{Kim:2023kyy,
    author = "Kim, Hyungjin and Mitridate, Andrea",
    title = "{Stochastic ultralight dark matter fluctuations in pulsar timing arrays}",
    eprint = "2312.12225",
    archivePrefix = "arXiv",
    primaryClass = "hep-ph",
    reportNumber = "DESY-23-192",
    doi = "10.1103/PhysRevD.109.055017",
    journal = "Phys. Rev. D",
    volume = "109",
    number = "5",
    pages = "055017",
    year = "2024"
}

@article{Dror:2025nvg,
    author = "Dror, Jeff A. and Wei, Qiushi",
    title = "{Pulsar timing detection of ultralight vector dark matter}",
    eprint = "2505.22719",
    archivePrefix = "arXiv",
    primaryClass = "hep-ph",
    doi = "10.1103/hh8p-gmxl",
    journal = "Phys. Rev. D",
    volume = "112",
    number = "7",
    pages = "075024",
    year = "2025"
}

@article{Eberhardt:2024ocm,
    author = "Eberhardt, Andrew and Liang, Qiuyue and Ferreira, Elisa G. M.",
    title = "{Simulations of Shapiro, Gravitational, and Doppler time delays in pulsar networks for ultralight dark matter}",
    eprint = "2411.18051",
    archivePrefix = "arXiv",
    primaryClass = "astro-ph.CO",
    doi = "10.1103/jwy2-lpd8",
    journal = "Phys. Rev. D",
    volume = "112",
    number = "12",
    pages = "123036",
    year = "2025"
}

@article{Foster:2026mvs,
    author = "Foster, Joshua W. and Boddy, Kimberly K. and Dror, Jeff A. and Lee, Vincent S. H. and Mitridate, Andrea and Smith, Tristan L. and Taylor, Kelsie and Trickle, Tanner",
    title = "{Correlated signals of ultralight scalar dark matter in pulsar timing}",
    eprint = "2607.24912",
    archivePrefix = "arXiv",
    primaryClass = "astro-ph.CO",
    month = "7",
    year = "2026"
}

@article{Kim:2026dgd,
    author = "Kim, Yechan and Lee, Hye-Sung",
    title = "{Wave-envelope dark matter beyond the monochromatic paradigm}",
    eprint = "2604.14480",
    archivePrefix = "arXiv",
    primaryClass = "hep-ph",
    doi = "10.1103/5wft-r6dl",
    journal = "Phys. Rev. D",
    volume = "114",
    number = "5",
    pages = "055045",
    year = "2026"
}

@article{Kim:2004rp,
    author = "Kim, Jihn E. and Nilles, Hans Peter and Peloso, Marco",
    title = "{Completing natural inflation}",
    eprint = "hep-ph/0409138",
    archivePrefix = "arXiv",
    doi = "10.1088/1475-7516/2005/01/005",
    journal = "JCAP",
    volume = "01",
    pages = "005",
    year = "2005"
}

@article{Dimopoulos:2005ac,
    author = "Dimopoulos, S. and Kachru, S. and McGreevy, J. and Wacker, Jay G.",
    title = "{N-flation}",
    eprint = "hep-th/0507205",
    archivePrefix = "arXiv",
    reportNumber = "SLAC-PUB-11016, SU-ITP-05-08",
    doi = "10.1088/1475-7516/2008/08/003",
    journal = "JCAP",
    volume = "08",
    pages = "003",
    year = "2008"
}

@article{Svrcek:2006yi,
    author = "Svrcek, Peter and Witten, Edward",
    title = "{Axions In String Theory}",
    eprint = "hep-th/0605206",
    archivePrefix = "arXiv",
    reportNumber = "SLAC-PUB-11894",
    doi = "10.1088/1126-6708/2006/06/051",
    journal = "JHEP",
    volume = "06",
    pages = "051",
    year = "2006"
}

@article{Arvanitaki:2009fg,
    author = "Arvanitaki, Asimina and Dimopoulos, Savas and Dubovsky, Sergei and Kaloper, Nemanja and March-Russell, John",
    title = "{String Axiverse}",
    eprint = "0905.4720",
    archivePrefix = "arXiv",
    primaryClass = "hep-th",
    doi = "10.1103/PhysRevD.81.123530",
    journal = "Phys. Rev. D",
    volume = "81",
    pages = "123530",
    year = "2010"
}

@article{Guo:2020tla,
    author = "Guo, Huai-Ke and Sinha, Kuver and Sun, Chen and Swaim, Joshua and Vagie, Daniel",
    title = "{Two-scalar Bose-Einstein condensates: from stars to galaxies}",
    eprint = "2010.15977",
    archivePrefix = "arXiv",
    primaryClass = "astro-ph.CO",
    doi = "10.1088/1475-7516/2021/10/028",
    journal = "JCAP",
    volume = "10",
    pages = "028",
    year = "2021"
}

@article{Glennon:2023jsp,
    author = "Glennon, Noah and Musoke, Nathan and Prescod-Weinstein, Chanda",
    title = "{Simulations of multifield ultralight axionlike dark matter}",
    eprint = "2302.04302",
    archivePrefix = "arXiv",
    primaryClass = "astro-ph.CO",
    doi = "10.1103/PhysRevD.107.063520",
    journal = "Phys. Rev. D",
    volume = "107",
    number = "6",
    pages = "063520",
    year = "2023"
}

@article{Mirasola:2024pmw,
    author = "Mirasola, Anthony E. and Musoke, Nathan and Neyrinck, Mark C. and Prescod-Weinstein, Chanda and Zagorac, J. Luna",
    title = "{The three phases of self-gravitating scalar field ground states}",
    eprint = "2410.02663",
    archivePrefix = "arXiv",
    primaryClass = "astro-ph.CO",
    doi = "10.1088/1475-7516/2026/06/007",
    journal = "JCAP",
    volume = "06",
    pages = "007",
    year = "2026"
}

@article{Huang:2022ffc,
    author = "Huang, Hsinhao and Schive, Hsi-Yu and Chiueh, Tzihong",
    title = "{Cosmological simulations of two-component wave dark matter}",
    eprint = "2212.14288",
    archivePrefix = "arXiv",
    primaryClass = "astro-ph.CO",
    doi = "10.1093/mnras/stad998",
    journal = "Mon. Not. Roy. Astron. Soc.",
    volume = "522",
    number = "1",
    pages = "515--534",
    year = "2023"
}

@article{Cyncynates:2021xzw,
    author = "Cyncynates, David and Giurgica-Tiron, Tudor and Simon, Olivier and Thompson, Jedidiah O.",
    title = "{Resonant nonlinear pairs in the axiverse and their late-time direct and astrophysical signatures}",
    eprint = "2109.09755",
    archivePrefix = "arXiv",
    primaryClass = "hep-ph",
    doi = "10.1103/PhysRevD.105.055005",
    journal = "Phys. Rev. D",
    volume = "105",
    number = "5",
    pages = "055005",
    year = "2022"
}

@article{Cyncynates:2022wlq,
    author = "Cyncynates, David and Simon, Olivier and Thompson, Jedidiah O. and Weiner, Zachary J.",
    title = "{Nonperturbative structure in coupled axion sectors and implications for direct detection}",
    eprint = "2208.05501",
    archivePrefix = "arXiv",
    primaryClass = "hep-ph",
    doi = "10.1103/PhysRevD.106.083503",
    journal = "Phys. Rev. D",
    volume = "106",
    number = "8",
    pages = "083503",
    year = "2022"
}

@article{Murai:2024nsp,
    author = "Murai, Kai and Narita, Yuma and Takahashi, Fuminobu and Yin, Wen",
    title = "{QCD axion dark matter from level crossing with refined adiabatic condition}",
    eprint = "2412.10232",
    archivePrefix = "arXiv",
    primaryClass = "hep-ph",
    reportNumber = "TU-1252",
    doi = "10.1007/JHEP04(2025)124",
    journal = "JHEP",
    volume = "04",
    pages = "124",
    year = "2025"
}

@article{Fukuda:2019ewf,
    author = "Fukuda, Hajime and Nakayama, Kazunori",
    title = "{Aspects of Nonlinear Effect on Black Hole Superradiance}",
    eprint = "1910.06308",
    archivePrefix = "arXiv",
    primaryClass = "hep-ph",
    reportNumber = "UT-19-23",
    doi = "10.1007/JHEP01(2020)128",
    journal = "JHEP",
    volume = "01",
    pages = "128",
    year = "2020"
}

@article{Lyu:2025lue,
    author = "Lyu, Zhen-Hong and Cai, Rong-Gen and Guo, Zong-Kuan and He, Jian-Feng and Liu, Jing",
    title = "{Ring formation from black hole superradiance through repeated particle production on bound orbits}",
    eprint = "2507.03490",
    archivePrefix = "arXiv",
    primaryClass = "gr-qc",
    doi = "10.1103/3r41-xyj3",
    journal = "Phys. Rev. D",
    volume = "112",
    number = "10",
    pages = "104066",
    year = "2025"
}

@article{Zhu:2025enp,
    author = "Zhu, Zhi-Qing and Piao, Yun-Song and Zhang, Jun",
    title = "{Black hole superradiance of interacting multifield}",
    eprint = "2509.10892",
    archivePrefix = "arXiv",
    primaryClass = "gr-qc",
    doi = "10.1103/fscx-79nm",
    journal = "Phys. Rev. D",
    volume = "113",
    number = "6",
    pages = "063048",
    year = "2026"
}

@article{Greene:1998pb,
    author = "Greene, Patrick B. and Kofman, Lev and Starobinsky, Alexei A.",
    title = "{Sine-Gordon parametric resonance}",
    eprint = "hep-ph/9808477",
    archivePrefix = "arXiv",
    reportNumber = "CITA-98-33",
    doi = "10.1016/S0550-3213(99)00018-8",
    journal = "Nucl. Phys. B",
    volume = "543",
    pages = "423--443",
    year = "1999"
}

@article{Soda:2017dsu,
    author = "Soda, Jiro and Urakawa, Yuko",
    title = "{Cosmological imprints of string axions in plateau}",
    eprint = "1710.00305",
    archivePrefix = "arXiv",
    primaryClass = "astro-ph.CO",
    reportNumber = "KOBE-COSMO-17-13",
    doi = "10.1140/epjc/s10052-018-6246-6",
    journal = "Eur. Phys. J. C",
    volume = "78",
    number = "9",
    pages = "779",
    year = "2018"
}

@article{Fukunaga:2019unq,
    author = "Fukunaga, Hayato and Kitajima, Naoya and Urakawa, Yuko",
    title = "{Efficient self-resonance instability from axions}",
    eprint = "1903.02119",
    archivePrefix = "arXiv",
    primaryClass = "astro-ph.CO",
    doi = "10.1088/1475-7516/2019/06/055",
    journal = "JCAP",
    volume = "06",
    pages = "055",
    year = "2019"
}

@article{Arvanitaki:2019rax,
    author = "Arvanitaki, Asimina and Dimopoulos, Savas and Galanis, Marios and Lehner, Luis and Thompson, Jedidiah O. and Van Tilburg, Ken",
    title = "{Large-misalignment mechanism for the formation of compact axion structures: Signatures from the QCD axion to fuzzy dark matter}",
    eprint = "1909.11665",
    archivePrefix = "arXiv",
    primaryClass = "astro-ph.CO",
    doi = "10.1103/PhysRevD.101.083014",
    journal = "Phys. Rev. D",
    volume = "101",
    number = "8",
    pages = "083014",
    year = "2020"
}

@article{Co:2020dya,
    author = "Co, Raymond T. and Hall, Lawrence J. and Harigaya, Keisuke and Olive, Keith A. and Verner, Sarunas",
    title = "{Axion Kinetic Misalignment and Parametric Resonance from Inflation}",
    eprint = "2004.00629",
    archivePrefix = "arXiv",
    primaryClass = "hep-ph",
    reportNumber = "LCTP-20-06, UMN-TH-3912/20, FTPI-MINN-20/02",
    doi = "10.1088/1475-7516/2020/08/036",
    journal = "JCAP",
    volume = "08",
    pages = "036",
    year = "2020"
}

@article{Nakayama:2021avl,
    author = "Nakayama, Kazunori and Yin, Wen",
    title = "{Hidden photon and axion dark matter from symmetry breaking}",
    eprint = "2105.14549",
    archivePrefix = "arXiv",
    primaryClass = "hep-ph",
    doi = "10.1007/JHEP10(2021)026",
    journal = "JHEP",
    volume = "10",
    pages = "026",
    year = "2021"
}

@article{Dror:2018pdh,
    author = "Dror, Jeff A. and Harigaya, Keisuke and Narayan, Vijay",
    title = "{Parametric Resonance Production of Ultralight Vector Dark Matter}",
    eprint = "1810.07195",
    archivePrefix = "arXiv",
    primaryClass = "hep-ph",
    doi = "10.1103/PhysRevD.99.035036",
    journal = "Phys. Rev. D",
    volume = "99",
    number = "3",
    pages = "035036",
    year = "2019"
}

@article{Masaki:2019ggg,
    author = "Masaki, Emi and Aoki, Arata and Soda, Jiro",
    title = "{Stability of Axion Dark Matter-Photon Conversion}",
    eprint = "1909.11470",
    archivePrefix = "arXiv",
    primaryClass = "hep-ph",
    reportNumber = "KOBE-COSMO-19-17",
    doi = "10.1103/PhysRevD.101.043505",
    journal = "Phys. Rev. D",
    volume = "101",
    number = "4",
    pages = "043505",
    year = "2020"
}

@article{Carenza:2019vzg,
    author = {Carenza, Pierluca and Mirizzi, Alessandro and Sigl, G{\"u}nter},
    title = "{Dynamical evolution of axion condensates under stimulated decays into photons}",
    eprint = "1911.07838",
    archivePrefix = "arXiv",
    primaryClass = "hep-ph",
    doi = "10.1103/PhysRevD.101.103016",
    journal = "Phys. Rev. D",
    volume = "101",
    number = "10",
    pages = "103016",
    year = "2020"
}

@article{Arza:2020eik,
    author = "Arza, Ariel and Schwetz, Thomas and Todarello, Elisa",
    title = "{How to suppress exponential growth{\textemdash}on the parametric resonance of photons in an axion background}",
    eprint = "2004.01669",
    archivePrefix = "arXiv",
    primaryClass = "hep-ph",
    doi = "10.1088/1475-7516/2020/10/013",
    journal = "JCAP",
    volume = "10",
    pages = "013",
    year = "2020"
}

@article{Jaeckel:2021xyo,
    author = "Jaeckel, Joerg and Schenk, Sebastian",
    title = "{Challenging the Stability of Light Millicharged Dark Matter}",
    eprint = "2102.08394",
    archivePrefix = "arXiv",
    primaryClass = "hep-ph",
    reportNumber = "IPPP/20/81",
    doi = "10.1103/PhysRevD.103.103523",
    journal = "Phys. Rev. D",
    volume = "103",
    number = "10",
    pages = "103523",
    year = "2021"
}

@article{Kitajima:2018zco,
    author = "Kitajima, Naoya and Soda, Jiro and Urakawa, Yuko",
    title = "{Gravitational wave forest from string axiverse}",
    eprint = "1807.07037",
    archivePrefix = "arXiv",
    primaryClass = "astro-ph.CO",
    reportNumber = "KOBE-COSMO-18-07",
    doi = "10.1088/1475-7516/2018/10/008",
    journal = "JCAP",
    volume = "10",
    pages = "008",
    year = "2018"
}

@article{Delgado:2023psl,
    author = "Delgado, Paola C. M.",
    title = "{Gravitational wave resonance in ultralight dark matter halos}",
    eprint = "2309.09946",
    archivePrefix = "arXiv",
    primaryClass = "hep-ph",
    doi = "10.1103/PhysRevD.108.123539",
    journal = "Phys. Rev. D",
    volume = "108",
    number = "12",
    pages = "123539",
    year = "2023"
}

@article{Unal:2022ooa,
    author = "Unal, Caner and Urban, Federico R. and Kovetz, Ely D.",
    title = "{Probing ultralight scalar, vector and tensor dark matter with pulsar timing arrays}",
    eprint = "2209.02741",
    archivePrefix = "arXiv",
    primaryClass = "astro-ph.CO",
    doi = "10.1016/j.physletb.2024.138830",
    journal = "Phys. Lett. B",
    volume = "855",
    pages = "138830",
    year = "2024"
}

@article{Janssen:2014dka,
    author = "Janssen, Gemma and others",
    editor = "Bourke, Tyler L. and others",
    title = "{Gravitational wave astronomy with the SKA}",
    eprint = "1501.00127",
    archivePrefix = "arXiv",
    primaryClass = "astro-ph.IM",
    doi = "10.22323/1.215.0037",
    journal = "PoS",
    volume = "AASKA14",
    pages = "037",
    year = "2015"
}

@article{Knapp-Perez:2025tns,
    author = "Knapp-Perez, V. and Mohlabeng, Gopolang and Ratz, Michael and Tait, Tim M. P.",
    title = "{Thermal history of non-equilibrated scalars}",
    eprint = "2507.21523",
    archivePrefix = "arXiv",
    primaryClass = "hep-ph",
    reportNumber = "UCI-HEP-TR-2025-09",
    doi = "10.1088/1475-7516/2026/03/002",
    journal = "JCAP",
    volume = "03",
    pages = "002",
    year = "2026"
}

@article{Hinterbichler:2010es,
    author = "Hinterbichler, Kurt and Khoury, Justin",
    title = "{Symmetron Fields: Screening Long-Range Forces Through Local Symmetry Restoration}",
    eprint = "1001.4525",
    archivePrefix = "arXiv",
    primaryClass = "hep-th",
    doi = "10.1103/PhysRevLett.104.231301",
    journal = "Phys. Rev. Lett.",
    volume = "104",
    pages = "231301",
    year = "2010"
}

@article{Hinterbichler:2011ca,
    author = "Hinterbichler, Kurt and Khoury, Justin and Levy, Aaron and Matas, Andrew",
    title = "{Symmetron Cosmology}",
    eprint = "1107.2112",
    archivePrefix = "arXiv",
    primaryClass = "astro-ph.CO",
    doi = "10.1103/PhysRevD.84.103521",
    journal = "Phys. Rev. D",
    volume = "84",
    pages = "103521",
    year = "2011"
}

@article{Cembranos:2018ulm,
    author = "Cembranos, J. A. R. and Maroto, A. L. and N{\'u}{\~n}ez Jare{\~n}o, S. J. and Villarrubia-Rojo, H.",
    title = "{Constraints on anharmonic corrections of Fuzzy Dark Matter}",
    eprint = "1805.08112",
    archivePrefix = "arXiv",
    primaryClass = "astro-ph.CO",
    doi = "10.1007/JHEP08(2018)073",
    journal = "JHEP",
    volume = "08",
    pages = "073",
    year = "2018"
}

@article{Garcia:2023abs,
    author = "Garc{\'\i}a, Raquel Galazo and Brax, Philippe and Valageas, Patrick",
    title = "{Solitons and halos for self-interacting scalar dark matter}",
    eprint = "2304.10221",
    archivePrefix = "arXiv",
    primaryClass = "astro-ph.CO",
    doi = "10.1103/PhysRevD.109.043516",
    journal = "Phys. Rev. D",
    volume = "109",
    number = "4",
    pages = "043516",
    year = "2024"
}

@article{Koo:2025jkx,
    author = "Koo, Hyeonmo and Lee, Jae-Weon",
    title = "{Dynamical friction for circular orbits in self-interacting ultralight dark matter and Fornax globular clusters}",
    eprint = "2504.19219",
    archivePrefix = "arXiv",
    primaryClass = "astro-ph.GA",
    doi = "10.1088/1475-7516/2026/01/020",
    journal = "JCAP",
    volume = "01",
    pages = "020",
    year = "2026"
}

@article{Hobbs:2006tempo2,
    author = "Hobbs, G. B. and Edwards, R. T. and Manchester, R. N.",
    title = "{TEMPO2, a new pulsar timing package. I: Overview}",
    eprint = "astro-ph/0603381",
    archivePrefix = "arXiv",
    doi = "10.1111/j.1365-2966.2006.10302.x",
    journal = "Mon. Not. Roy. Astron. Soc.",
    volume = "369",
    pages = "655--672",
    year = "2006"
}

@article{vanHaasteren:2013,
    author = "van Haasteren, Rutger and Levin, Yuri",
    title = "{Understanding and analysing time-correlated stochastic signals in pulsar timing}",
    eprint = "1202.5932",
    archivePrefix = "arXiv",
    primaryClass = "astro-ph.IM",
    doi = "10.1093/mnras/sts097",
    journal = "Mon. Not. Roy. Astron. Soc.",
    volume = "428",
    number = "2",
    pages = "1147--1159",
    year = "2013"
}

@article{NANOGrav:2023noise,
    author = "Agazie, Gabriella and others",
    collaboration = "NANOGrav",
    title = "{The NANOGrav 15 yr Data Set: Detector Characterization and Noise Budget}",
    eprint = "2306.16218",
    archivePrefix = "arXiv",
    primaryClass = "astro-ph.HE",
    doi = "10.3847/2041-8213/acda88",
    journal = "Astrophys. J. Lett.",
    volume = "951",
    number = "1",
    pages = "L10",
    year = "2023"
}

@article{Tiburzi:2016,
    author = "Tiburzi, C. and Hobbs, G. and Kerr, M. and Coles, W. A. and Dai, S. and Manchester, R. N. and Possenti, A. and Shannon, R. M. and You, X. P.",
    title = "{A study of spatial correlations in pulsar timing array data}",
    doi = "10.1093/mnras/stv2143",
    journal = "Mon. Not. Roy. Astron. Soc.",
    volume = "455",
    number = "4",
    pages = "4339--4350",
    year = "2016"
}

@article{Lentati:2016ygu,
    author = "Lentati, L. and others",
    title = "{From spin noise to systematics: stochastic processes in the first International Pulsar Timing Array data release}",
    eprint = "1602.05570",
    archivePrefix = "arXiv",
    primaryClass = "astro-ph.HE",
    doi = "10.1093/mnras/stw395",
    journal = "Mon. Not. Roy. Astron. Soc.",
    volume = "458",
    number = "2",
    pages = "2161--2187",
    year = "2016"
}

@article{Reardon:2023gzh,
    author = "Reardon, Daniel J. and others",
    title = "{Search for an Isotropic Gravitational-wave Background with the Parkes Pulsar Timing Array}",
    eprint = "2306.16215",
    archivePrefix = "arXiv",
    primaryClass = "astro-ph.HE",
    journal = "Astrophys. J. Lett.",
    volume = "951",
    number = "1",
    pages = "L6",
    year = "2023"
}

\end{document}